\documentclass[prb,
reprint,
twocolumn,
aps,
superscriptaddress,
bibnotes
]{revtex4-2}
\usepackage{graphicx}
\usepackage{adjustbox}
\usepackage{dcolumn}
\usepackage{multirow}
\usepackage{makecell}
\usepackage{bm}
\usepackage{latexsym}
\usepackage{amsmath}
\usepackage{amssymb}

\usepackage{hyperref}
\hypersetup{bookmarks,
            colorlinks,
           citecolor=red,
            filecolor=blue,
           urlcolor=blue,
           pdfpagemode=None}
\usepackage{braket}

\makeatletter

\def\@runin@to@section#1#2#3{#1#2#3---}
\def\@runin@tos@section#1#2{#1#2---}

\AtBeginDocument{%
  \let\PRB@section\section
  \edef\PRB@secnumdepth{\number\c@secnumdepth}%

  \setcounter{secnumdepth}{0}%
  \def\section{%
    \@startsection{section}{1}{\parindent}%
      {0pt}{0pt}
      {\normalfont\normalsize\itshape}%
  }%

  \@booleanfalse\acknowledgments@sw

  \prepdef\appendix{%
    \par
    \let\section\PRB@section
    \setcounter{secnumdepth}{\PRB@secnumdepth}%
  }%
}

\makeatother

\def \cN{\mathcal{N}}

\def \B{{\bm B}}

\def \H{{\bm H}}

\def \S{{\bm S}}

\def \f{{\bm f}}

\def \m{{\bm m}}

\def \r{{\bm r}}

\def \n{{\bm n}}
\def \g{{\bm g}}
\def \k{{\bm k}}

\def \x{{\bm x}}
\def \y{{\bm y}}
\def \z{{\bm z}}
\def \u{{\bm u}}
\def \v{{\bm v}}
\def \R{{\bm R}}
\def \X{{\bm X}}
\def \D{{\bm D}}

\def \ens{\mathrm{ens}}
\def \config{\mathrm{config}}

\newcommand{\subfigref}[2]{\hyperref[#1]{\ref*{#1}#2}}

\usepackage[normalem]{ulem}
\usepackage{xcolor}

\begin{document}
\title{Quantum Noise Spectroscopy of 
Activated Dynamics}
\author{Jiajie Cheng}
\affiliation{Department of Physics, Carnegie Mellon University, Pittsburgh, Pennsylvania 15213, USA}
\author{Zhongyuan Liu}
\affiliation{Department of Physics, Washington University, St. Louis, Missouri 63130, USA}
\author{Chunhao Bao}
\affiliation{Department of Physics, Washington University, St. Louis, Missouri 63130, USA}
\author{Chong Zu}
\email[Contact author: ]{zu@wustl.edu}
\affiliation{Department of Physics, Washington University, St. Louis, Missouri 63130, USA}
\affiliation{Center for Quantum Leaps, Washington University, St. Louis, Missouri 63130, USA}
\author{Shubhayu Chatterjee}
\email[Contact author: ]{shubhayuchatterjee@cmu.edu}
\affiliation{Department of Physics, Carnegie Mellon University, Pittsburgh, Pennsylvania 15213, USA}

\begin{abstract}
Thermally activated Arrhenius dynamics of metastable many-body states is ubiquitous in nature. 
However, a quantitative extraction of the associated activation energy barriers remains a significant challenge. 
We show that decoherence noise spectroscopy by defect spin-qubits can detect and characterize activated dynamics in a proximate material.
Focusing on vortex dynamics in thin-film superconductors with disorder, we develop a theoretical framework to extract the barrier energy scale from the measured decoherence rate. 
We utilize this framework to extract typical vortex pinning potentials from decoherence data of nitrogen-vacancy (NV) centers near a high-$T_c$ cuprate and a conventional superconductor NbSe$_2$. 
Our results establish decoherence noise spectroscopy as a powerful probe of thermally activated dynamics and energy barriers in disordered quantum materials.
\end{abstract}

\maketitle

\section{Introduction}
A remarkably broad class of physical phenomena can be described by thermally activated dynamics of many-body systems in metastable states~\cite{makarov2024failed}. 
Examples of such phenomena span a wide range of length and energy scales, ranging from chemical reactions involving the crossing of activation barriers at the atomic scale~\cite{Kramers1940}, to the unfolding of protein molecules to enter cells~\cite{eaton2000fast}, and even to false vacuum decay in quantum field theory at cosmological scales~\cite{devoto2022false}. 
In condensed matter systems, the delicate interplay of disorder and interactions enables fluctuations between metastable states in a variety of contexts, such as superconducting vortices locally pinned by disorder~\cite{AndersonKim64,Blatter2003}, spin textures in magnets~\cite{zhi2015magnetic}, or polarization domains in relaxor ferroelectrics~\cite{cowley2011relaxing}. 
Despite this diversity, the characteristic timescales of such processes are typically governed by Arrhenius-type dynamics, in which thermal fluctuations enable the system to overcome an energy barrier~\cite{Kramers1940}.
However, obtaining quantitative estimates of the relevant barriers,  whether for escape from a metastable local energy minimum or for transitions between metastable states in a free-energy landscape, remains a major theoretical and experimental challenge. 

Here, we propose and analyze quantum noise spectroscopy as a technique to detect and characterize the slow dynamics of metastable quantum many-body states. 
Specifically, such glassy dynamics leads to fluctuations of the local electromagnetic field sourced by the constituent degrees of freedom, and can be sensed by a qubit placed proximate to the system of interest. 
The resulting decoherence rate of the qubit is determined by the noisy magnetic or electric field that originates from the Arrhenius-type dynamics of the source, such as currents~\cite{Agarwal2016,Nieva2018,CD2022,DC2022}, spins~\cite{Flebus_2018,CRD2019,Nieva2022}, or electrical polarization~\cite{sahay2025noise}.
By a quantitative analysis of the measured decoherence dynamics, we can extract the characteristic energy barriers governing the underlying metastable states.

We highlight the effectiveness of our approach by focusing on a specific context: magnetic noise arising from thermally activated motion of topological defects called vortices, each hosting a quantized magnetic flux $\Phi_0 = h/(2e)$, in disordered thin-film superconductors. 
To this end, we relate the qubit decoherence rate to magnetic noise arising from thermal rearrangements of vortices that locally resemble a nearly ordered vortex lattice but lack global order, and can be described by a diffusive kernel.
This establishes a connection between the measured noise, the vortex diffusion constant, and the underlying energy barriers governing the dynamics.
We subsequently demonstrate the applicability of our theoretical framework by a quantitative extraction of the thermal activation barrier for vortex motion in a thin-film cuprate and NbSe$_2$.
We conclude by providing a microscopic interpretation of the activation barrier in terms of single-vortex pinning potentials governed by superconducting coherence volumes.  
Our work thus establishes a route from measurable qubit decoherence to quantitative information about the energy landscape of a many-body system.

\section{Experimental set-up}
We begin by introducing the basic experimental set-up: an isolated spin-qubit (or an ensemble of qubits) is placed at a distance $z_0$ from the material which hosts the metastable states.   
Our proposed technique is quite general, and applies to any qubit, such as solid-state spin defects, neutral atoms, or ions, that can couple to fluctuating electromagnetic fields.
However, for concreteness, we will describe our results in the context of a spin-qubit coupled to fluctuating magnetic fields $\B(t)$. 
Accordingly, the qubit Hamiltonian takes the form \cite{RMP_NV_sensing,rovny2024nanoscale,liu2025noise_BSSCO}:
\begin{equation*}
\mathcal{H}_q(t)=\hbar\left[\Omega + \gamma_e B_{\|}(t)\right]\sigma_z/2,
\end{equation*}
where $\Omega$ is the qubit's intrinsic splitting, $\gamma_e$ is the electron gyromagnetic ratio, $\B(t)$ denotes a time-dependent magnetic field arising from fluctuations of its sources, and the subscript $\parallel$ indicates projection on the qubit quantization axis $\hat{\n}_q$ in real space.

\begin{figure*}[t]
    \centering
    \includegraphics[width=1.0\linewidth]{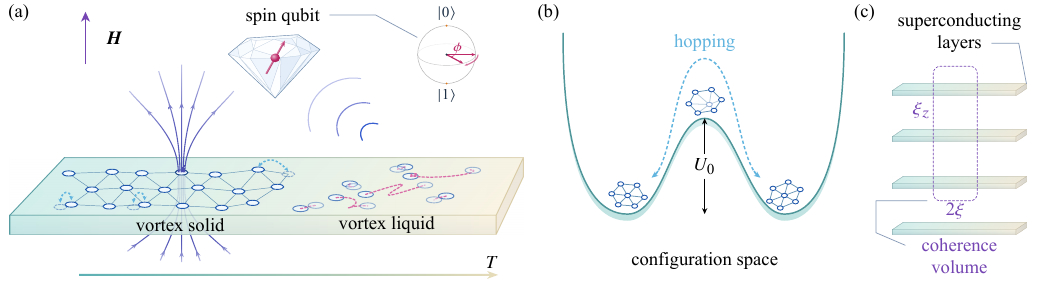}
    \caption{
    (a) Experimental set-up: the NV centers functioning as spin qubits are placed at a distance from the superconducting film. Under an applied field $\mu_0\H$, as temperature $T$ increases, the system transitions from a vortex solid state to a vortex liquid state. The decoherence noise measures the timescale over which a qubit loses its phase coherence in the equatorial plane of the Bloch sphere. Two mechanisms of magnetic noise: vortex configuration hopping across the pinning potential or activation energy barrier (blue dashed double-headed arrows); vortex motion around the pinning sites (red dashed lines), usually described by Langevin dynamics.
    (b) The energy landscape in configuration space: the system hops between metastable states of vortex configuration, driven by thermal activation to cross the energy barrier of the pinning potential $U_0$. 
    (c) Layered superconducting film and the cylindrical effective coherence volume across multiple layers.
    }
    \label{fig:Schematics}
\end{figure*}

Interaction with environmental fluctuations causes the qubit to lose quantum coherence. Specifically, for a qubit initialized in a superposition state of $|0\rangle$ and $|1\rangle$, the longitudinal field component $B_{\|}(t)$ introduces a relative phase $\phi(\tau) = \gamma_e \int_0^\tau dt \, B_{\|}(t)$ over the evolution time $\tau$. Assuming Gaussian noise statistics and dominance of dephasing over depolarization, the decoherence profile of the qubit is set by $e^{-2\langle\phi^2(\tau)\rangle}$, where $\langle...\rangle$ represents averaging over several experimental runs~\cite{machado2023quantum}. 
An experimental control pulse sequence can be used to implement a frequency-filter function $W_\tau(\omega)$ that selects a certain frequency range of longitudinal magnetic noise $\mathcal{N}_{\parallel}$
, which gives
\begin{equation}\label{Eq:1_phase}
\begin{aligned}
\left\langle\phi^2(\tau)\right\rangle&=\left(\frac{\gamma_e}{2}\right)^2 \int_{-\infty}^{\infty} \frac{d \omega}{2 \pi} W_\tau(\omega) \mathcal{N}_{\parallel}(\omega),\text{ where} \\
\mathcal{N}_{\parallel}(\omega)&=\int_{-\infty}^{\infty} d t \, e^{i \omega t}\left\langle B_{\parallel}(t) B_{\parallel}(0)\right\rangle_T ~.
\end{aligned}
\end{equation}
Physically, the longitudinal magnetic noise is characterized by its correlation timescale and fluctuation amplitude.
For a single qubit placed in a spin bath, the dynamics are dominated by long-range dipolar interactions $ B \sim r^{-3}$ well below room temperature \cite{NV_T_H_mechanisms}, where the bath correlation time $\tau_{c}$ originates from flip-flops among the bath spins. For example, for qubit states of nitrogen-vacancy (NV) centers in diamonds, $\tau_c$ is in the $\mu\mathrm{s}$ range and inversely proportional to the nitrogen concentration \cite{Decoherence_NV}. It modifies the sample-induced magnetic correlations by an extra factor of $e^{-|t|/\tau_c}$ in the time domain; correspondingly, it enters the magnetic noise tensor through a Lorentzian. 
The magnetic field fluctuation amplitude can be captured by an rms frequency fluctuation strength $\Delta^2=\gamma_e^2 \sum_j\langle B_{\|, j}^2\rangle$ that sums all longitudinal field contributions from other spins.
With specific dynamical decoupling (DD) sequences, the decoherence exponent scales differently with $\tau$ (see Supplemental Material~\ref{sm:decoh_spin_bath} for details).

\section{Noise from vortex dynamics}
We now characterize the magnetic noise $\cN_{\|}$  [Eq.~\eqref{Eq:1_phase}], which has an amplitude of $(\Delta/\gamma_e)^2$ and is weighted by a Lorentzian due to spin-bath dynamics. In the following, we consider magnetic noise induced by the motion of superconducting vortices as a concrete example [Fig.~\subfigref{fig:Schematics}{(a)}].
The key physical quantity that determined $\cN_{\|}$ in the dynamical vortex-density correlation function $C_{n_v n_v}(\k,\omega) = \langle n_v(\k, \omega) n_v(-\k,-\omega) \rangle$.
The mean vortex density $\bar{n}_v =\mu_0H/\Phi_0$ is a conserved quantity fixed by the external field $H$.
Hence, coarse-grained density fluctuations satisfy the continuity equation $\partial_t n_v+\bm\nabla \cdot \bm{J}_v=0$. 
Local density gradients lead to a vortex current $\bm{J}_v=-D \bm\nabla n_v+\bm\zeta$, where $D$ is the vortex diffusivity and $\bm\zeta$ represents stochastic Gaussian white noise. 
Assuming local thermal equilibrium, $\bm\zeta$ is constrained by the fluctuation-dissipation theorem as
$\left\langle\zeta(\k, \omega) \zeta\left(\k^{\prime}, \omega^{\prime}\right)\right\rangle_T=2 \chi k_B T D \cdot \delta\left(\k+\k^{\prime}\right) \delta\left(\omega+\omega^{\prime}\right)$, where $\chi=\left(\partial n_v / \partial \mu\right)_T$ is the susceptibility (or compressibility) defined by equilibrium fluctuations. 
For such diffusive motion, the correlator $C_{n_v n_v}$ takes the form
\begin{equation*}
    C_{n_v n_v}(\k, \omega)=\frac{2 k_B T \chi D k^2}{\omega^2+\left(D k^2\right)^2},
\end{equation*}
Collecting the above equations, we arrive at the noise tensor described by a diffusive kernel, 
\begin{equation}\label{Eq:2_noise}
\begin{aligned}
\mathcal{N}_{\|}(\omega)&=\left(\frac{\Delta}{\gamma_e}\right)^2 \frac{2\tau_c}{1+\left(\omega \tau_c\right)^2}, \quad \text{ where}\\
\left(\frac{\Delta}{\gamma_e}\right)^2&=\int \frac{d^2 \k}{(2\pi)^2} |B_0^{z}(\k)|^2 C_{n_v n_v}(\k, \omega)  .
\end{aligned}
\end{equation}
In the second line, we fixed $\hat{\n}_q=\hat{\z}$. The fluctuation strength is expressed by integrating the correlator weighted by a geometric factor $|B_0^{z}(\k)|^2$ arising from the single-vortex magnetic field in momentum space, $B_0^z(\k)=ke^{-k z_0}\phi_M(k)$. It derives from the magnetic scalar potential that includes the sample thickness $d$, the penetration depth $\lambda_L$, and the distance $z_0$:
\begin{equation*}
\begin{aligned}
    \phi_M(\k)&=\frac{\Phi_0}{k\left(1+k^2 \lambda_L^2\right)} \cdot c_1(k), \text{ where} \\
    c_1(k)^{-1}&=1+\frac{k \lambda_L}{\sqrt{1+k^2 \lambda_L^2}} \operatorname{coth}\left(\frac{d}{2 \lambda_L} \sqrt{1+k^2 \lambda_L^2}\right)~.
\end{aligned}
\end{equation*}
Therefore, the noise can be computed by integrating over momentum up to a cutoff set by the smallest length scale $z_0\ll\ell_\omega = \sqrt{D/\omega} \ll\lambda_L, d$. This allows us to find the asymptotes of the field component.
For momenta close to $k_{\max}\sim\left(2 z_0\right)^{-1}$, if  $k\gg k_{\min}=\max(\lambda_L^{-1}, d^{-1})$, then $\left|B_0^z(\k)\right|^2 \simeq \Phi_0^2 e^{-2 k z_0}/(4 k^4 \lambda_L^4)$. For momenta $0<k\ll k_{\min}$, $k\lambda_L\ll1$, $\left|B_0^z(\k)\right|^2 \simeq \Phi_0^2$.
Upon integration, the noise exhibits an effective $\mathcal{N}_{\|}\propto D^{-1}$ scaling.

In the MHz range that the NV qubit is most sensitive to, the leading mechanism for this diffusive motion is vortex configuration hopping over activation-energy barriers, with a characteristic attempt frequency on the order of megahertz \cite {Kwok_2016}.  Compared with that, the noise arising from the low-energy small-displacement Langevin motion around each pinning site is negligible.
The activation-energy barriers $U$ correspond to the energy difference between unstable states and neighboring metastable energy minima in the configuration space [Fig.~\subfigref{fig:Schematics}{(b)}]. 
When the barrier height is high (large $U$), the thermally activated hopping rate is strongly suppressed, and conversely, it is enhanced significantly when $U$ is small.

To quantify this behavior, we note that the energy barrier can be linked to the configuration-space diffusion tensor, which in turn scales with the diffusion constant in real space.
At finite times, a configuration state either remains trapped or undergoes a thermally activated escape over the barrier. Driven by stochastic thermal fluctuations, the exact moment of escape is governed by a distribution of first-passage times across the barrier. Solving a backward Fokker--Planck equation yields the survival probability of remaining unescaped, which directly connects the mean first-passage time to the barrier height. 
The diffusion timescale is determined by the inverse of the mean first-passage time. Under the Kramers approximation $U\gg k_B T$ \cite{Kramers1940}, the relevant diffusion constant scales exponentially with $U/(k_B T)$ and follows the empirical Arrhenius law \cite{Arrhenius1889b},
\begin{equation}\label{Eq:3_diffusion}
D=D_0\exp \left(-\frac{U}{k_B T}\right) .
\end{equation}
In a system without an external driving force or current, there is no net drift in any direction and the barrier is isotropic, $U=U_0$.

\section{Extraction of energy scales}
To experimentally verify this mechanism, one can measure the spin-coherence fluorescence contrast, whose decay profile is $C(\tau)\propto e^{-2\langle\phi^2(\tau)\rangle}=e^{-(\tau\Gamma)^p}$. Here, due to the nature of the specific DD sequence, the decay profile picks up a stretched exponent $p$ explicitly by $p=d \ln \left[2\left\langle\phi^2(\tau)\right\rangle\right]/d \ln \tau$. The qubit ensemble stretched exponent is usually half that of the single-qubit for the same DD sequence, as proved using the distribution $P(\Delta)$ \cite{Decoherence_NV}.
Also, for ensemble measurement, one needs to replace $\Delta\to\Delta_{\ens} / \sqrt{2}$, and $\tau_c\to\tau_{c,\ens}$ in single-qubit expression Eq.~\eqref{Eq:2_noise}.
Combining Eqs.~\eqref{Eq:1_phase},~\eqref{Eq:2_noise}, and~\eqref{Eq:3_diffusion}, using $\Delta_{\ens}\propto D^{-\frac12} \propto \Gamma_2^{p_{2,\ens}}$, 
we arrive at the noise scaling with the energy barrier $U_0$,
\begin{equation}\label{Eq:4_noise_pinning}
\begin{aligned}
\Gamma_2(T, H) \propto \exp \left[\frac{U_0(T, H)}{2 p_{2,\ens} k_B T}\right],
\end{aligned}
\end{equation}
where $p_{2,\ens}=3/2$ for the XY-$N$ sequence used in the ensemble experiment. For the single-qubit experiment, one can simply replace $2 p_{2,\ens}\to p_2$ in the above equation to obtain the scaling.

Furthermore, we demonstrate this decoherence spectroscopy of the energy barrier, mainly based on our NV ensemble experiment on thin-film Bi$_2$Sr$_2$CaCu$_2$O$_{8+\delta}$(BSCCO). The $200$-$\mathrm{nm}$-thick cuprate sample is exfoliated onto the surface of a diamond, where the NV ensemble is created at $z_0\sim40~\mathrm{nm}$ under the surface. 
The decoherence measurement consists of two cycles of laser polarization, microwave pulse sequences, and fluorescence readout. Fluorescence is collected before and after the pulse sequence over time $\tau$. By counting the difference in fluorescence between the bright and dark states, one can define the fluorescence contrast $C(\tau)$.
The in- and out-of-contact $T_2$ decoherence rates are denoted by $\Gamma_2^{\mathrm{IC}}$ and $\Gamma_2^{\mathrm{OOC}}$, respectively. Then, one can subtract the $p_{2,\ens}$-th powers of these two quantities to obtain the noise from the sample, denoted as $\Gamma_2$:
\begin{equation*}
    \left(\Gamma_2\right)^{p_{2,\ens}} = \left(\Gamma_2^\mathrm{IC}\right)^{p_{2,\ens}} - \left(\Gamma_2^\mathrm{OOC}\right)^{p_{2,\ens}}.
\end{equation*}
To study different vortex phases, we choose our applied fields in the London limit $H_{c1}\lesssim H\ll H_{c2}$, $\mu_0H=55,~120,~200~\mathrm{G}$. In this limit, vortices do not overlap, and their separation is much larger than the coherence length (vortex core size), $a_v\gg\xi$. The field-cooling temperature window investigated extends from above $T_c\approx91~\mathrm{K}$ to as low as $10~\mathrm{K}$.

\begin{figure*}
    \centering
    \includegraphics[width=1.0\linewidth]{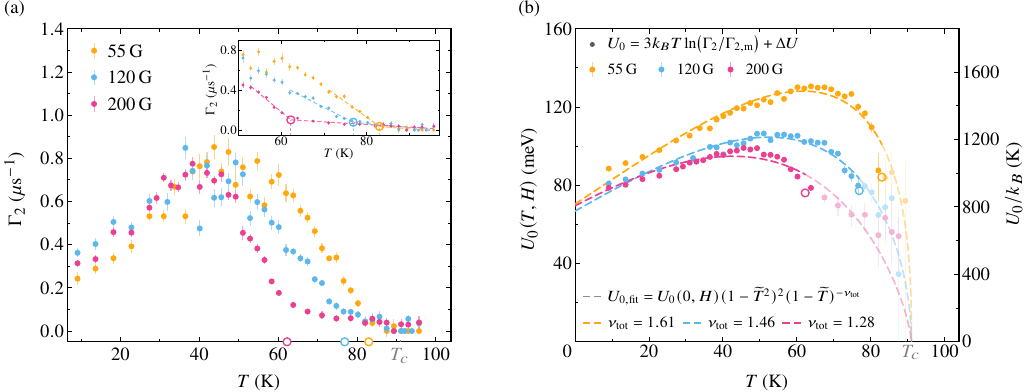}
    \caption{(a) NV ensemble Measured $\Gamma_2(T)$ for thin-film Bi$_2$Sr$_2$CaCu$_2$O$_{8+\delta}$(BSCCO) under applied field $\mu_0H=55,120,200~\mathrm{G}$. $\Gamma_2$ is defined by the $1/p_{2,\ens}$-th power of the difference between the $p_{2,\ens}$-th powers of the in-contact and out-of-contact noise, $p_{2,\ens}=3/2$.
    Inset: around the vortex solid-liquid first-order transition, with hollow points denoting fitted melting temperatures. 
    Melting temperatures $T_m$ (circles) are determined by the intersection of two linear fits to the first derivative. $T_m(55~\mathrm{G})=82.99~\mathrm{K}$, $T_m(120~\mathrm{G})=76.88~\mathrm{K}$, $T_m(200~\mathrm{G})=62.26~\mathrm{K}$.
    (b) Effective pinning potential $U_0(T,H)$ based on Eq.~\eqref{Eq:4_noise_pinning} and fitted $U_{0,\mathrm{fit}}(T,H)$ (dashed lines) based on $T<T_m$ data. The reference potential is chosen as $U_0(T_c, H)=0$.
    }
    \label{fig:Gamma_2_exp_BSCCO}
\end{figure*}

As shown in Fig.~\subfigref{fig:Gamma_2_exp_BSCCO}{(a)}, as we field-cool the sample, the $T_2$ noise initially flattens out, followed by a sudden jump, it then peaks at about $50~\mathrm{K}$, before dropping back to zero at sufficiently low temperatures. The sharp jump is characteristic of a first-order phase transition, where a vortex liquid phase transitions into a solid phase. We mark these melting temperatures as $T_m$, and the temperatures where noise maximizes are $T^*$ \cite{liu2025noise_BSSCO}. Our measured $T_m$ is close to the $T_m$ values reported in Ref.~\onlinecite{Vortex_Phase_Diagram}, and $T^*$ is close to $T_g$ reported in Ref.~\onlinecite{Vortex_Phase_Diagram}. Reference~\onlinecite{Vortex_Phase_Diagram} applies an in-plane ac shaking field to equilibrate the vortex matter and identifies $T_g$ by a sharp step in the slope $d B/d T$, establishing it as a glass transition \cite{vortex_glass_cross,Bragg_glass}.

More importantly, we can extract the energy barrier from the $T_2$ noise. Intuitively, the solid phase has a higher activation barrier than the liquid phase. As the temperature increases to the critical temperature, the vortices strongly overlap due to the divergence of the coherence lengths, and all energy barriers disappear, providing $U_0(T_c, H)=0$. However, the corresponding decoherence noise is too weak to be detected around $T_c$. Therefore, the melting point serves as a valid noise reference level for extracting the activation energy difference. The corresponding pinning potential difference can be determined by $U_0(T, H)= 2 p_{2,\ens} k_B T \ln [\Gamma_2(T, H)/\Gamma_2(T_m, H)] + \Delta U$, shifted to satisfy $U(T_c, H)=0$, as the discrete dots shown in Fig.~\subfigref{fig:Gamma_2_exp_BSCCO}{(b)}. The highest potential barrier extracted is $\sim 1000~\mathrm{K}$, comparable to that reported in the epitaxial BSCCO thin film \cite{wagner1994thermally,therm_activ_BSCCO}.

\section{Microscopic origin}
At the microscopic level, thermally activated configurational hopping proceeds predominantly along the minimum-energy path connecting adjacent local minima. In the context of vortex-density diffusion, assuming that the pinning energy scale dominates the vortex–vortex interaction scale (as verified below) allows us to identify this barrier with the pinning potential. This effective energy barrier corresponds to the local depinning of individual or small groups of vortices from their pinning centers, while the surrounding vortex configuration remains nearly unchanged.
Intuitively, this is related to the condensation energy scale $\Delta f_{\mathrm{ns}}$, which is the decrease in free-energy density from a normal state (e.g., a vortex core) to a superconducting state. This is because during configurational change, a vortex can move to regions that were previously superconducting. 
Therefore, the pinning potential is related to the condensation energy in an effective volume. 
In the dilute vortex limit $a_v\gtrsim\lambda_L$, single-vortex pinning dominates vortex-bundle pinning since the interaction is relatively weaker. 
The effective volume reduces to a single-vortex columnar coherence volume $V \sim \pi \xi^2\xi_z$ [Fig.~\subfigref{fig:Schematics}{(c)}], whose in-plane size is set by the vortex core radius $\xi$ and out-of-plane effective correlation length $\xi_z$. The pinning potential can be written as
\begin{equation}\label{Eq:5_pinning_energy}
\begin{aligned}
U_0&=\Delta f_{\mathrm{ns}} \cdot V,\text{ where}\\
\Delta f_{\mathrm{ns}}&=\mu_0 H_c^2/2, \quad V = \pi\xi^2 \xi_z,
\end{aligned}
\end{equation}
where $H_c$ is the thermodynamic critical field.

The extracted pinning potential can be used to study the critical divergence of the coherence lengths. We fit the solid-phase data using curves [dashed lines in Fig.~\subfigref{fig:Gamma_2_exp_BSCCO}{(b)}] as follows: 
\begin{equation*}
U_{0,\mathrm{fit}}(T, H)=\frac{\mu_0 H_c(T)^2}{2} \pi \xi^{2}(T) \xi_z(T).
\end{equation*}
Here, the critical field follows an empirical scaling $H_c(T) = H_c(0)\left[1-(T/T_c)^2\right]$ \cite{Gorter1935,cuprate_free_energy}, with $\mu_0H_c(0)\approx0.56~\mathrm{T}$ for $\lambda_L(0)=260~\mathrm{nm}$ and $\xi(0)=1.6~\mathrm{nm}$ \cite{bsccolondon}.
The critical divergence of the in-plane coherence length is $\xi(T)=\xi(0)\left(1-T / T_c\right)^{-\nu}$ (the mean-field limit gives $\nu=1/2$ \cite{Ginzburg_Landau}). Similarly, we can set the out-of-plane coherence length $\xi_z(T)=\xi_z(0)\left(1-T / T_c\right)^{-\nu_z}$. The volume scales as $V(T)=V(0)(1-T/T_c)^{2\nu+\nu_z}$. In the fits, we first find $2\nu+\nu_z$ based on the shape of $U_0(T, H)$ in solid phase, then fix $U_0(T_c,H)=0$, and find $\xi_z(0)$ accordingly.

These fits provide similar values of $\xi_z(0)\approx11~\mathrm{nm}$ (roughly 7 layers of bilayer CuO$_2$ as one superconducting layer). Effectively, the stack of pancake vortices collectively hops to cross the pinning potential. We can also find the interaction energy scale of the 7 layers $V\sim 10~\mathrm{meV}\ll U_0$, providing a sanity check. Consider the mean-field $\nu=0.5$, the fitted $\nu_z$ decreases from $\sim0.6$ at $55~\mathrm{G}$ to $\sim0.2$ (weak temperature dependence) at $200~\mathrm{G}$, indicating a dimensional crossover from 3D to quasi-2D for stronger fields. For a similar $\xi_z(0)$, a larger $\nu_z$ leads to faster divergence and thus a larger length $\xi_z(T)$. The shape of $U_0(T)$ reflects the competition between the decay of the condensation energy and the divergence of coherence lengths as $T \to T_c$. Therefore, we expect a peak at an intermediate temperature $T/T_c=\nu_{\rm{tot}}/(4-\nu_{\rm{tot}})$, $\nu_{\rm{tot}}=2\nu+\nu_z$. Above $T_m$, $U_0(T)$ drops rapidly to zero, reflecting the vortex liquid's small activation energy. Below $T_m$, $U_0(T)$ increases slightly before decaying slowly to a finite value. Since $U_0(T)$ does not decrease as fast as $k_B T$, the measured noise $\Gamma_2$ is suppressed. suppressed. The competition between the pinning potential and thermal energy, governed by the ratio $U_0(T)/(k_B T)$, may account for the observed peak in the decoherence noise. We also find a flatter energy landscape with reduced energy barriers in high fields, probably due to stronger inter-vortex interactions given the smaller separation $a_v\sim H^{-\frac12}$ [Fig.~\subfigref{fig:Gamma_2_exp_BSCCO}{(b)}].

A similar analysis can be conducted for the recent decoherence spectroscopy of thin-film NbSe$_2$ \cite{jayaram2025probing,NbSe2_raw_data} as shown in the Supplementary Material~\ref{sm:micro_origin}. At $2000~\mathrm{G}$, the fitted $\xi_z(0)\approx0.34~\mathrm{nm}$ (similar to the thickness of the Se-Nb–Se trilayer as one superconducting layer) and $\nu_z\sim0.2$ also indicate a quasi-2D behavior for a strong field. The vortices live effectively within the trilayer.

\section{Summary and discussion}
In this work, we demonstrate the capability of NV decoherence noise spectroscopy in detecting vortex dynamics and extracting the pinning energy scale and length scale.
In our theoretical framework, the noise relates to the diffusive timescale of configuration hopping over the activation energy barrier. Based on a scaling analysis, one can determine the dimension crossover of the coherence length. For high-field vortex-bundle pinning, one needs to modify the effective volume as in Eq.~\eqref{Eq:5_pinning_energy}; for nonzero driving current $J$, the tilted pinning potential $|U(J)-U_0|\sim J\Phi_0$ shapes an anisotropic energy landscape \cite{AndersonKim64} and facilitates vortex creep \cite{creep_scaling,flux_creep}, both of which remains to be investigated.

In the future, quantum noise spectroscopy could be extended to probe activation energy barriers of configurational changes on comparable timescales. To achieve that, one can design a different qubit and engineer filter functions selecting specific frequency range. For any specific pulse sequence used with stretched exponent $p_2$, one can simply modify the Arrhenius law as in Eq.~\eqref{Eq:4_noise_pinning}.
Looking ahead, integrating our noise spectroscopy approach into nanoscale multimodal quantum sensing platforms capable of simultaneous magnetic, electric, and thermal imaging will establish a universal platform to probe Arrhenius-type thermally activated dynamics across diverse systems, spanning quantum materials, chemical reactions, and biological processes \cite{casola2018probing,marchiori2022nanoscale,li2026multimodal,aslam2023quantum,Du2024RMP}.

\section{Acknowledgements}
We gratefully acknowledge helpful conversations with I. Esterlis and N. P. de Leon. 
C. Z. acknowledges support from the National Science Foundation under Grant No. 2514391.

\emph{Note added.} Near completion of this work, we learned of a related study~\cite{cheng2026signaturesvortexdynamicsbi2sr2cacu2o8x}, which explains the measured small-field decoherence rate in BSCCO via Arrhenius-type dynamics.
Our results broadly agree where they overlap.

\bibliography{T2_vortex}

@article{rovny2024nanoscale,
  title={Nanoscale diamond quantum sensors for many-body physics},
  author={Rovny, Jared and Gopalakrishnan, Sarang and Bleszynski Jayich, Ania C. and Maletinsky, Patrick and Demler, Eugene and de Leon, Nathalie P},
  journal={Nat. Rev. Phys.},
  volume={6},
  number={12},
  pages={753--768},
  year={2024},
  publisher={Nature Publishing Group UK London},
  url = {https://doi.org/10.1038/s42254-024-00775-4}
}

@article{wagner1994thermally,
  title = {Thermally activated flux movement and critical transport current density in epitaxial {Bi}$_{2}${Sr}$_{2}${CaCu}$_{2}${O}$_{8+\delta}$ films},
  author = {Wagner, P. and Hillmer, F. and Frey, U. and Adrian, H.},
  journal = {Phys. Rev. B},
  volume = {49},
  issue = {18},
  pages = {13184--13192},
  numpages = {0},
  year = {1994},
  month = {May},
  publisher = {American Physical Society},
  doi = {10.1103/PhysRevB.49.13184},
  url = {https://doi.org/10.1103/PhysRevB.49.13184}
}

@article{RMP_NV_sensing,
  title = {Sensitivity optimization for {NV}-diamond magnetometry},
  author = {Barry, John F. and Schloss, Jennifer M. and Bauch, Erik and Turner, Matthew J. and Hart, Connor A. and Pham, Linh M. and Walsworth, Ronald L.},
  journal = {Rev. Mod. Phys.},
  volume = {92},
  issue = {1},
  pages = {015004},
  numpages = {68},
  year = {2020},
  month = {Mar},
  publisher = {American Physical Society},
  doi = {10.1103/RevModPhys.92.015004},
  url = {https://doi.org/10.1103/RevModPhys.92.015004}
}

@misc{cheng2026signaturesvortexdynamicsbi2sr2cacu2o8x,
      title={Signatures of vortex dynamics in {Bi}$_2${Sr}$_2${CaCu}$_2${O}$_{8+x}$ revealed by multimodal quantum sensing}, 
      author={Kai-Hung Cheng and Zeeshawn Kazi and Rhine Samajdar and Yifan F. Zhang and Hideyuki Watanabe and Genda Gu and David A. Huse and Sarang Gopalakrishnan and Philip Kim and Nathalie P. de Leon},
      year={2026},
      eprint={2612.16119},
      archivePrefix={arXiv},
      primaryClass={quant-ph},
      url={https://arxiv.org/abs/2612.16119}, 
}

@misc{liu2025noise_BSSCO,
      title={Quantum noise spectroscopy of superconducting dynamics in a cuprate thin film}, 
      author={Zhongyuan Liu and Ruotian Gong and Jaewon Kim and Oriana K. Diessel and Jiajie Cheng and Qiaozhi Xu and Zackary Rehfuss and Xinyi Du and Guanghui He and Abhishek Singh and Yun Suk Eo and Erik A. Henriksen and G. D. Gu and Norman Y. Yao and Francisco Machado and Sheng Ran and Shubhayu Chatterjee and Chong Zu},
      year={2026},
      eprint={2502.04439},
      archivePrefix={arXiv},
      primaryClass={cond-mat.supr-con},
      url={https://arxiv.org/abs/2502.04439}, 
}

@article{cheng2026QN,
  title = {Qubit noise spectroscopy of superconducting dynamics in a magnetic field},
  author = {Cheng, Jiajie and Kim, Jaewon and Diessel, Oriana K. and Zu, Chong and Chatterjee, Shubhayu},
  journal = {Phys. Rev. B},
  volume = {114},
  issue = {33},
  pages = {334504},
  numpages = {50},
  year = {2026},
  month = {Dec},
  publisher = {American Physical Society},
  doi = {10.1103/dyvk-lwc6},
  url = {https://doi.org/10.1103/dyvk-lwc6}
}

@article{machado2023quantum,
  title={Quantum noise spectroscopy of dynamical critical phenomena},
  author={Machado, Francisco and Demler, Eugene A. and Yao, Norman Y. and Chatterjee, Shubhayu},
  journal={Phys. Rev. Lett.},
  volume={131},
  number={7},
  pages={070801},
  year={2023},
  publisher={APS},
  url = {https://doi.org/10.1103/PhysRevLett.131.070801}
}

@book{schweiger2001principles,
  title     = {{Principles of Pulse Electron Paramagnetic Resonance}},
  author    = {Schweiger, Arthur and Jeschke, Gunnar},
  year      = {2001},
  publisher = {Oxford University Press},
  address   = {Oxford, UK},
  isbn      = {978-0-19-850634-8},
  doi       = {10.1093/oso/9780198506348.001.0001}
}

@article{Depolarization_NV,
  title = {Depolarization Dynamics in a Strongly Interacting Solid-State Spin Ensemble},
  author = {Choi, Joonhee and Choi, Soonwon and Kucsko, Georg and Maurer, Peter C. and Shields, Brendan J. and Sumiya, Hitoshi and Onoda, Shinobu and Isoya, Junichi and Demler, Eugene and Jelezko, Fedor and Yao, Norman Y. and Lukin, Mikhail D.},
  journal = {Phys. Rev. Lett.},
  volume = {118},
  issue = {9},
  pages = {093601},
  numpages = {6},
  year = {2017},
  month = {Mar},
  publisher = {American Physical Society},
  doi = {10.1103/PhysRevLett.118.093601},
  url = {https://doi.org/10.1103/PhysRevLett.118.093601}
}

@article{Decoherence_NV,
  title = {Decoherence of ensembles of nitrogen-vacancy centers in diamond},
  author = {Bauch, Erik and Singh, Swati and Lee, Junghyun and Hart, Connor A. and Schloss, Jennifer M. and Turner, Matthew J. and Barry, John F. and Pham, Linh M. and Bar-Gill, Nir and Yelin, Susanne F. and Walsworth, Ronald L.},
  journal = {Phys. Rev. B},
  volume = {102},
  issue = {13},
  pages = {134210},
  numpages = {9},
  year = {2020},
  month = {Oct},
  publisher = {American Physical Society},
  doi = {10.1103/PhysRevB.102.134210},
  url = {https://doi.org/10.1103/PhysRevB.102.134210}
}

@article{Spin_bath_exp,
author = {G. de Lange  and Z. H. Wang  and D. Ristè  and V. V. Dobrovitski  and R. Hanson },
title = {Universal Dynamical Decoupling of a Single Solid-State Spin from a Spin Bath},
journal = {Science},
volume = {330},
number = {6000},
pages = {60-63},
year = {2010},
doi = {10.1126/science.1192739},
URL = {https://www.science.org/doi/abs/10.1126/science.1192739}
}

@article{NV_T_H_mechanisms,
  title = {Temperature- and Magnetic-Field-Dependent Longitudinal Spin Relaxation in Nitrogen-Vacancy Ensembles in Diamond},
  author = {Jarmola, A. and Acosta, V. M. and Jensen, K. and Chemerisov, S. and Budker, D.},
  journal = {Phys. Rev. Lett.},
  volume = {108},
  issue = {19},
  pages = {197601},
  numpages = {5},
  year = {2012},
  month = {May},
  publisher = {American Physical Society},
  doi = {10.1103/PhysRevLett.108.197601},
  url = {https://doi.org/10.1103/PhysRevLett.108.197601}
}

@book{Abragam1961,
  author    = {Abragam, Anatole},
  title     = {{The Principles of Nuclear Magnetism}},
  publisher = {Clarendon Press},
  address   = {Oxford, UK},
  series    = {International Series of Monographs on Physics},
  volume    = {32},
  year      = {1961},
  isbn      = {978-0-19-851236-3},
  url       = {https://oup.com/academic/product/principles-of-nuclear-magnetism-9780198520146}
}

@article{Klauder_Anderson_1961,
  title = {Spectral Diffusion Decay in Spin Resonance Experiments},
  author = {Klauder, J. R. and Anderson, P. W.},
  journal = {Phys. Rev.},
  volume = {125},
  issue = {3},
  pages = {912--932},
  numpages = {0},
  year = {1962},
  month = {Feb},
  publisher = {American Physical Society},
  doi = {10.1103/PhysRev.125.912},
  url = {https://doi.org/10.1103/PhysRev.125.912}
}

@article{spin_dynamics_ens,
  title = {Decoherence dynamics of a single spin versus spin ensemble},
  author = {Dobrovitski, V. V. and Feiguin, A. E. and Awschalom, D. D. and Hanson, R.},
  journal = {Phys. Rev. B},
  volume = {77},
  issue = {24},
  pages = {245212},
  numpages = {6},
  year = {2008},
  month = {Jun},
  publisher = {American Physical Society},
  doi = {10.1103/PhysRevB.77.245212},
  url = {https://doi.org/10.1103/PhysRevB.77.245212}
}

@book{Kamenev, 
  address={Cambridge, UK}, 
  edition={2}, 
  title={{Field Theory of Non-equilibrium Systems}}, 
  publisher={Cambridge University Press}, 
  author={Kamenev, Alex}, 
  year={2023}, 
  url={https://doi.org/10.1017/9781108769266}
}

@book{gardiner1985handbook,
  title={{Handbook of Stochastic Methods: For Physics, Chemistry and the Natural Sciences}},
  author={Gardiner, Crispin W},
  edition={2},
  journal={Springer series in synergetics},
  year={1985},
  publisher={Springer Berlin Heidelberg},
  url={https://link.springer.com/book/9783540707127}
}

@article{Pontryagin_Andronov_Vitt_1933,
  author  = {L. Pontryagin and A. Andronov and A. Vitt},
  title = {On the statistical treatment of dynamical systems},
  journal = {Zh. Eksp. Teor. Fiz.},
  volume  = {3},
  pages   = {165},
  year    = {1933},
  note    = {[translated by J. B. Barbour and reprinted in \href{https://doi.org/10.1017/CBO9780511897818.012}{\textit{Noise in Nonlinear Dynamics}}, 1989, edited by F. Moss and P. V. E. McClintock (Cambridge University Press, Cambridge, UK) Vol.~1, p.~329--348]}
}

@article{Einstein1905,
author = {Einstein, A.},
title = {Über die von der molekularkinetischen Theorie der Wärme geforderte Bewegung von in ruhenden Flüssigkeiten suspendierten Teilchen},
journal = {Ann. Phys.},
volume = {322},
number = {8},
pages = {549-560},
doi = {https://doi.org/10.1002/andp.19053220806},
url = {https://doi.org/10.1002/andp.19053220806},
year = {1905}
}

@article{Kramers1940,
title = {Brownian motion in a field of force and the diffusion model of chemical reactions},
journal = {Physica},
volume = {7},
number = {4},
pages = {284-304},
year = {1940},
issn = {0031-8914},
doi = {https://doi.org/10.1016/S0031-8914(40)90098-2},
url = {https://doi.org/10.1016/S0031-8914(40)90098-2},
author = {H.A. Kramers}
}

@article{Arrhenius1889b,
url = {https://doi.org/10.1515/zpch-1889-0416},
title = {{Über die Reaktionsgeschwindigkeit bei der Inversion von Rohrzucker durch Säuren}},
author = {Svante Arrhenius},
pages = {226--248},
volume = {4U},
number = {1},
journal = {Z. Phys. Chem.},
doi = {doi:10.1515/zpch-1889-0416},
year = {1889},
}

@book{vankampen2007stochastic,
  author    = {Van Kampen, N. G.},
  title     = {{Stochastic Processes in Physics and Chemistry}},
  edition   = {3},
  year      = {2007},
  publisher = {North-Holland},
  isbn      = {978-0-444-52965-7},
  doi       = {10.1016/B978-0-444-52965-7.X5000-4},
  langid    = {english},
  address   = {Amsterdam}
}

@article{Kwok_2016,
doi = {10.1088/0034-4885/79/11/116501},
url = {https://doi.org/10.1088/0034-4885/79/11/116501},
year = {2016},
month = {sep},
publisher = {IOP Publishing},
volume = {79},
number = {11},
pages = {116501},
author = {Kwok, Wai-Kwong and Welp, Ulrich and Glatz, Andreas and Koshelev, Alexei E and Kihlstrom, Karen J and Crabtree, George W},
title = {Vortices in high-performance high-temperature superconductors},
journal = {Rep. Prog. Phys.}
}

@article{kuboFDT1966,
  title = {The Fluctuation-Dissipation Theorem},
  author = {Kubo, R},
  year = {1966},
  month = jan,
  journal = {Rep. Prog. Phys.},
  volume = {29},
  number = {1},
  pages = {255--284},
  issn = {00344885},
  doi = {10.1088/0034-4885/29/1/306}
}

@incollection{Blatter2003,
  author={Blatter, G. and Geshkenbein, V. B.},
  editor={Bennemann, K. H. and Ketterson, J. B.},
  title={Vortex Matter},
  bookTitle={{The Physics of Superconductors: Vol. I. Conventional and High-$T_c$ Superconductors}},
  year={2003},
  publisher={Springer Berlin Heidelberg},
  address={Berlin, Heidelberg},
  pages={725--936},
  isbn={978-3-642-55675-3},
  doi={10.1007/978-3-642-55675-3_10},
  url={https://doi.org/10.1007/978-3-642-55675-3_10}
}

@article{AndersonKim64,
  title = {Hard Superconductivity: Theory of the Motion of {Abrikosov} Flux Lines},
  author = {Anderson, P. W. and Kim, Y. B.},
  journal = {Rev. Mod. Phys.},
  volume = {36},
  issue = {1},
  pages = {39--43},
  numpages = {0},
  year = {1964},
  month = {Jan},
  publisher = {American Physical Society},
  doi = {10.1103/RevModPhys.36.39},
  url = {https://doi.org/10.1103/RevModPhys.36.39}
}

@incollection{Fetter1969,
  author    = {Fetter, Alexander L. and Hohenberg, Pierre C.},
  title     = {Theory of Type {II} Superconductors},
  booktitle = {{Superconductivity: In Two Parts: Volume 2}},
  editor    = {Parks, R. D.},
  year      = {1969},
  publisher = {Routledge},
  address   = {New York},
  pages     = {817--923},
  isbn      = {978-0-203-73795-8},
  doi       = {10.1201/9780203737958},
  url       = {https://doi.org/10.1201/9780203737958}
}

@article{Carneiro_Brandt,
  title = {Vortex lines in films: Fields and interactions},
  author = {Carneiro, Gilson and Brandt, Ernst Helmut},
  journal = {Phys. Rev. B},
  volume = {61},
  issue = {9},
  pages = {6370--6376},
  numpages = {0},
  year = {2000},
  month = {Mar},
  publisher = {American Physical Society},
  doi = {10.1103/PhysRevB.61.6370},
  url = {https://doi.org/10.1103/PhysRevB.61.6370}
}

@article{London1935,
    author = {London, F. and London, H.},
    title = {The electromagnetic equations of the supraconductor},
    journal = {Proc. R. Soc. A},
    volume = {149},
    number = {866},
    pages = {71-88},
    year = {1935},
    month = {03},
    issn = {0080-4630},
    doi = {10.1098/rspa.1935.0048},
    url = {https://doi.org/10.1098/rspa.1935.0048},
}

@incollection{Gorter1935,
    author={Gorter, C. J. and Casimir, H.},
    title={{Zur Thermodynamik des Supraleitenden Zustandes}},
    bookTitle={{Archives du Mus{\'e}e Teyler: S{\'e}rie III, Vol. VIII Fascicule 1}},
    year={1935},
    publisher={Springer Netherlands},
    address={Dordrecht},
    pages={55--60},
    isbn={978-94-015-2998-3},
    doi={10.1007/978-94-015-2998-3_7},
    url={https://doi.org/10.1007/978-94-015-2998-3_7}
}

@article{Ginzburg_Landau,
    author={Ginzburg, V. L. and Landau, L. D.},
    title={On the Theory of Superconductivity},
    journal = {Zh. Eksp. Teor. Fiz.},
    volume = {20},
    pages = {1064},
    year = {1950},
    note = {[English reprint in
  \href{https://doi.org/10.1007/978-3-540-68008-6_4}
       {\textit{On Superconductivity and Superfluidity}}
  (Springer, Berlin, Heidelberg, 2009), pp.~113--137]},
}

@article{cuprate_free_energy,
  title = {Locating the pseudogap closing point in cuprate superconductors: Absence of entrant or reentrant behavior},
  author = {Tallon, Jeffery L. and Storey, James G. and Cooper, John R. and Loram, John W.},
  journal = {Phys. Rev. B},
  volume = {101},
  issue = {17},
  pages = {174512},
  numpages = {17},
  year = {2020},
  month = {May},
  publisher = {American Physical Society},
  doi = {10.1103/PhysRevB.101.174512},
  url = {https://doi.org/10.1103/PhysRevB.101.174512}
}

@article{Pin_pot_YBCO,
  title = {Temperature dependence of the pinning potential in {YBa}$_{2}${Cu}$_{3}${O}$_{7-x}$ superconductors},
  author = {Schalk, R. M. and Hosseinali, G. Samadi and Weber, H. W. and Proyer, S. and Schwab, P. and B{\"a}uerle, D. and Gr{\"u}ndorfer, S.},
  journal = {Phys. Rev. B},
  volume = {49},
  issue = {5},
  pages = {3511--3519},
  numpages = {0},
  year = {1994},
  month = {Feb},
  publisher = {American Physical Society},
  doi = {10.1103/PhysRevB.49.3511},
  url = {https://doi.org/10.1103/PhysRevB.49.3511}
}

@article{therm_activ_BSCCO,
  title = {Thermally Activated Dissipation in {Bi}$_{2.2}${Sr}$_{2}${Ca}$_{0.8}${Cu}$_{2}${O}$_{8+\delta}$},
  author = {Palstra, T. T. M. and Batlogg, B. and Schneemeyer, L. F. and Waszczak, J. V.},
  journal = {Phys. Rev. Lett.},
  volume = {61},
  issue = {14},
  pages = {1662--1665},
  numpages = {0},
  year = {1988},
  month = {Oct},
  publisher = {American Physical Society},
  doi = {10.1103/PhysRevLett.61.1662},
  url = {https://doi.org/10.1103/PhysRevLett.61.1662}
}

@article{Vortex_Phase_Diagram,
  title = {Equilibrium First-Order Melting and Second-Order Glass Transitions of the Vortex Matter in {Bi}$_{2}${Sr}$_{2}${CaCu}$_{2}${O}$_{8}$},
  author = {Beidenkopf, H. and Avraham, N. and Myasoedov, Y. and Shtrikman, H. and Zeldov, E. and Rosenstein, B. and Brandt, E. H. and Tamegai, T.},
  journal = {Phys. Rev. Lett.},
  volume = {95},
  issue = {25},
  pages = {257004},
  numpages = {4},
  year = {2005},
  month = {Dec},
  publisher = {American Physical Society},
  doi = {10.1103/PhysRevLett.95.257004},
  url = {https://doi.org/10.1103/PhysRevLett.95.257004}
}

@article{bsccolondon,
  title = {In-plane and $\hat{c}$-axis microwave penetration depth of {Bi$_2$Sr$_2$Ca$_1$Cu$_2$O$_{8+\delta}$} crystals},
  author = {Jacobs, T. and Sridhar, S. and Li, Qiang and Gu, G. D. and Koshizuka, N.},
  journal = {Phys. Rev. Lett.},
  volume = {75},
  issue = {24},
  pages = {4516--4519},
  numpages = {0},
  year = {1995},
  month = {Dec},
  publisher = {American Physical Society},
  doi = {10.1103/PhysRevLett.75.4516},
  url = {https://doi.org/10.1103/PhysRevLett.75.4516}
}

@article{thiel2016quantitative,
  title={Quantitative nanoscale vortex imaging using a cryogenic quantum magnetometer},
  author={Thiel, Lucas and Rohner, Dominik and Ganzhorn, Marc and Appel, Patrick and Neu, Elke and M{\"u}ller, B and Kleiner, Reinhold and Koelle, Dieter and Maletinsky, Patrick},
  journal={Nat. Nanotechnol.},
  volume={11},
  number={8},
  pages={677--681},
  year={2016},
  publisher={Nature Publishing Group UK London},
  doi={10.1038/nnano.2016.63},
  url={https://doi.org/10.1038/nnano.2016.63}
}

@phdthesis{Thiel_2019,
  author = {L. Thiel},
  title  = {Nanoscale magnetometry with a single spin in diamond at cryogenic temperatures},
  school = {University of Basel},
  year   = {2019},
  doi    = {10.5451/unibas-007110315},
  url    = {https://doi.org/10.5451/unibas-007110315}
}

@article{nader2014critical_NbSe2,
  title={Critical field of {2H-NbSe$_2$} down to {50mK}},
  author={Nader, Adel and Monceau, Pierre},
  journal={SpringerPlus},
  volume={3},
  number={1},
  pages={16},
  year={2014},
  publisher={Springer},
  doi={10.1186/2193-1801-3-16},
  url={https://doi.org/10.1186/2193-1801-3-16}
}

@article{eley2018glassy_NbSe2,
  title={Glassy Dynamics in a heavy ion irradiated {NbSe$_2$} crystal},
  author={Eley, Serena and Fotovat, R and Xiao, ZL and Chen, A and Chen, D and Leroux, M and Welp, U and Kwok, WK and Civale, L},
  journal={Sci. Rep.},
  volume={8},
  number={1},
  pages={13162},
  year={2018},
  publisher={Nature Publishing Group UK, London},
  doi={10.1038/s41598-018-31203-0},
  url={https://doi.org/10.1038/s41598-018-31203-0}
}

@article{jayaram2025probing,
  title = {Probing Vortex Dynamics in {2D} Superconductors with Scanning Quantum Microscope},
  author = {Jayaram, Sreehari and Lenger, Malik and Zhao, Dong and Pupim, Lucas and Taniguchi, Takashi and Watanabe, Kenji and Peng, Ruoming and Scheffler, Marc and St\"ohr, Rainer and Scheurer, Mathias S. and Smet, Jurgen and Wrachtrup, J\"org},
  journal = {Phys. Rev. Lett.},
  volume = {135},
  issue = {12},
  pages = {126001},
  numpages = {7},
  year = {2025},
  month = {Sep},
  publisher = {American Physical Society},
  doi = {10.1103/1fzm-pb1d},
  url = {https://doi.org/10.1103/1fzm-pb1d}
}

@dataset{NbSe2_raw_data,
  author    = {Peng, Ruoming and Jayaram, Sreehari and Lenger, Malik},
  year      = {2025},
  title     = {All raw data corresponding to manuscript "{Probing} Vortex Dynamics in {2D} Superconductors with Single-Spin Microscopy"},
  doi       = {10.5281/zenodo.15673254},
  note      = {{Zenodo}}
}

@article{energy_transfer_donor_luminescence,
    author = {Inokuti, Mitio and Hirayama, Fumio},
    title = {Influence of Energy Transfer by the Exchange Mechanism on Donor Luminescence},
    journal = {J. Chem. Phys.},
    volume = {43},
    number = {6},
    pages = {1978-1989},
    year = {1965},
    month = {09},
    issn = {0021-9606},
    doi = {10.1063/1.1697063},
    url = {https://doi.org/10.1063/1.1697063},
}

@article{klafter1985direct,
  title={Direct energy transfer in restricted geometries},
  author={Klafter, J and Blumen, A},
  journal={J. Lumin.},
  volume={34},
  number={1-2},
  pages={77--82},
  year={1985},
  publisher={Elsevier},
  url={https://doi.org/10.1016/0022-2313(85)90096-1},
  doi={10.1016/0022-2313(85)90096-1}
}

@article{vortex_glass_cross,
  title = {Thermal fluctuations, quenched disorder, phase transitions, and transport in type-{II} superconductors},
  author = {Fisher, Daniel S. and Fisher, Matthew P. A. and Huse, David A.},
  journal = {Phys. Rev. B},
  volume = {43},
  issue = {1},
  pages = {130--159},
  numpages = {0},
  year = {1991},
  month = {Jan},
  publisher = {American Physical Society},
  doi = {10.1103/PhysRevB.43.130},
  url = {https://doi.org/10.1103/PhysRevB.43.130}
}

@article{flux_creep,
  title = {Flux creep and current relaxation in high-{$T_c$} superconductors},
  author = {Feigel'man, M. V. and Geshkenbein, V. B. and Vinokur, V. M.},
  journal = {Phys. Rev. B},
  volume = {43},
  issue = {7},
  pages = {6263(R)--6265(R)},
  numpages = {0},
  year = {1991},
  month = {Mar},
  publisher = {American Physical Society},
  doi = {10.1103/PhysRevB.43.6263},
  url = {https://doi.org/10.1103/PhysRevB.43.6263}
}

@article{creep_scaling,
  title = {Scaling approach to pinning: Charge density waves and giant flux creep in superconductors},
  author = {Nattermann, Thomas},
  journal = {Phys. Rev. Lett.},
  volume = {64},
  issue = {20},
  pages = {2454--2457},
  numpages = {0},
  year = {1990},
  month = {May},
  publisher = {American Physical Society},
  doi = {10.1103/PhysRevLett.64.2454},
  url = {https://doi.org/10.1103/PhysRevLett.64.2454}
}

@article{Bragg_glass,
  title = {Elastic theory of flux lattices in the presence of weak disorder},
  author = {Giamarchi, Thierry and Le Doussal, Pierre},
  journal = {Phys. Rev. B},
  volume = {52},
  issue = {2},
  pages = {1242--1270},
  numpages = {0},
  year = {1995},
  month = {Jul},
  publisher = {American Physical Society},
  doi = {10.1103/PhysRevB.52.1242},
  url = {https://doi.org/10.1103/PhysRevB.52.1242}
}

@article{makarov2024failed,
  title={Failed barrier crossings tell a story},
  author={Makarov, Dmitrii E},
  journal={Physics},
  volume={17},
  pages={25},
  year={2024},
  publisher={APS},
  doi={10.1103/Physics.17.25},
  url = {https://doi.org/10.1103/Physics.17.25}
}

@article{eaton2000fast,
  title={Fast kinetics and mechanisms in protein folding},
  author={Eaton, William A and Mu{\~n}oz, Victor and Hagen, Stephen J and Jas, Gouri S and Lapidus, Lisa J and Henry, Eric R and Hofrichter, James},
  journal = {Annu. Rev. Biophys. Biomol. Struct.},
  volume = {29},
  number = {1},
  pages = {327--359},
  year = {2000},
  publisher = {Annual Reviews},
  doi = {10.1146/annurev.biophys.29.1.327}
}

@article{CD2022,
  title = {Single-spin qubit magnetic spectroscopy of two-dimensional superconductivity},
  author = {Chatterjee, Shubhayu and Dolgirev, Pavel E. and Esterlis, Ilya and Zibrov, Alexander A. and Lukin, Mikhail D. and Yao, Norman Y. and Demler, Eugene},
  journal = {Phys. Rev. Res.},
  volume = {4},
  issue = {1},
  pages = {L012001},
  numpages = {6},
  year = {2022},
  month = {Jan},
  publisher = {American Physical Society},
  doi = {10.1103/PhysRevResearch.4.L012001},
  url = {https://doi.org/10.1103/PhysRevResearch.4.L012001}
}

@article{DC2022,
  title = {Characterizing two-dimensional superconductivity via nanoscale noise magnetometry with single-spin qubits},
  author = {Dolgirev, Pavel E. and Chatterjee, Shubhayu and Esterlis, Ilya and Zibrov, Alexander A. and Lukin, Mikhail D. and Yao, Norman Y. and Demler, Eugene},
  journal = {Phys. Rev. B},
  volume = {105},
  issue = {2},
  pages = {024507},
  numpages = {27},
  year = {2022},
  month = {Jan},
  publisher = {American Physical Society},
  doi = {10.1103/PhysRevB.105.024507},
  url = {https://doi.org/10.1103/PhysRevB.105.024507}
}

@article{Agarwal2016,
  title = {Magnetic noise spectroscopy as a probe of local electronic correlations in two-dimensional systems},
  author = {Agarwal, Kartiek and Schmidt, Richard and Halperin, Bertrand and Oganesyan, Vadim and Zar\'and, Gergely and Lukin, Mikhail D. and Demler, Eugene},
  journal = {Phys. Rev. B},
  volume = {95},
  issue = {15},
  pages = {155107},
  numpages = {25},
  year = {2017},
  month = {Apr},
  publisher = {American Physical Society},
  doi = {10.1103/PhysRevB.95.155107},
  url = {https://doi.org/10.1103/PhysRevB.95.155107}
}

@article{CRD2019,
  title = {Diagnosing phases of magnetic insulators via noise magnetometry with spin qubits},
  author = {Chatterjee, Shubhayu and Rodriguez-Nieva, Joaquin F. and Demler, Eugene},
  journal = {Phys. Rev. B},
  volume = {99},
  issue = {10},
  pages = {104425},
  numpages = {23},
  year = {2019},
  month = {Mar},
  publisher = {American Physical Society},
  doi = {10.1103/PhysRevB.99.104425},
  url = {https://doi.org/10.1103/PhysRevB.99.104425}
}

@article{Nieva2022,
  title = {Probing hydrodynamic sound modes in magnon fluids using spin magnetometers},
  author = {Rodriguez-Nieva, Joaquin F. and Podolsky, Daniel and Demler, Eugene},
  journal = {Phys. Rev. B},
  volume = {105},
  issue = {17},
  pages = {174412},
  numpages = {12},
  year = {2022},
  month = {May},
  publisher = {American Physical Society},
  doi = {10.1103/PhysRevB.105.174412},
  url = {https://doi.org/10.1103/PhysRevB.105.174412}
}

@article{Flebus_2018,
  title = {Quantum-Impurity Relaxometry of Magnetization Dynamics},
  author = {Flebus, B. and Tserkovnyak, Y.},
  journal = {Phys. Rev. Lett.},
  volume = {121},
  issue = {18},
  pages = {187204},
  numpages = {5},
  year = {2018},
  month = {Nov},
  publisher = {American Physical Society},
  doi = {10.1103/PhysRevLett.121.187204},
  url = {https://doi.org/10.1103/PhysRevLett.121.187204}
}

@misc{sahay2025noise,
      title={Noise Electrometry of Polar and Dielectric Materials}, 
      author={Rahul Sahay and Pavel A. Volkov and Satcher Hsieh and Eric Parsonnet and Lane W. Martin and Ramamoorthy Ramesh and Norman Y. Yao and Shubhayu Chatterjee},
      year={2025},
      eprint={2111.09315},
      archivePrefix={arXiv},
      primaryClass={cond-mat.mtrl-sci},
      url={https://arxiv.org/abs/2111.09315},
      journal={arXiv preprint}
}

@article{zhi2015magnetic,
  title = {Magnetic structures, magnetic domains and topological magnetic textures of magnetic materials},
  author = {Zhang, Zhi-Dong},
  journal = {Acta Phys. Sin.},
  volume = {64},
  number = {6},
  pages = {067503},
  year = {2015},
  publisher = {Chinese Physical Society},
  doi = {10.7498/aps.64.067503}
}

@article{devoto2022false,
  title = {False vacuum decay: An introductory review},
  author = {Devoto, Federica and Devoto, Simone and Di Luzio, Luca and Ridolfi, Giovanni},
  journal = {J. Phys. G: Nucl. Part. Phys.},
  volume = {49},
  number = {10},
  pages = {103001},
  year = {2022},
  publisher = {IOP Publishing},
  doi = {10.1088/1361-6471/ac7f24}
}

@article{cowley2011relaxing,
  title = {Relaxing with relaxors: A review of relaxor ferroelectrics},
  author = {Cowley, R. A. and Gvasaliya, S. N. and Lushnikov, S. G. and Roessli, B. and Rotaru, G. M.},
  journal = {Adv. Phys.},
  volume = {60},
  number = {2},
  pages = {229--327},
  year = {2011},
  publisher = {Taylor \& Francis},
  doi = {10.1080/00018732.2011.555385}
}

@article{Nieva2018,
  title = {Probing one-dimensional systems via noise magnetometry with single spin qubits},
  author = {Rodriguez-Nieva, Joaquin F. and Agarwal, Kartiek and Giamarchi, Thierry and Halperin, Bertrand I. and Lukin, Mikhail D. and Demler, Eugene},
  journal = {Phys. Rev. B},
  volume = {98},
  issue = {19},
  pages = {195433},
  numpages = {16},
  year = {2018},
  month = {Nov},
  publisher = {American Physical Society},
  doi = {10.1103/PhysRevB.98.195433},
  url = {https://doi.org/10.1103/PhysRevB.98.195433}
}

@article{casola2018probing,
  title={Probing condensed matter physics with magnetometry based on nitrogen-vacancy centres in diamond},
  author={Casola, Francesco and Van Der Sar, Toeno and Yacoby, Amir},
  journal={Nat. Rev. Mat.},
  volume={3},
  number={1},
  pages={17088},
  year={2018},
  publisher={Nature Publishing Group},
  doi={10.1038/natrevmats.2017.88},
  url = {https://doi.org/10.1038/natrevmats.2017.88}
}

@article{marchiori2022nanoscale,
  title={Nanoscale magnetic field imaging for {2D} materials},
  author={Marchiori, Estefani and Ceccarelli, Lorenzo and Rossi, Nicola and Lorenzelli, Luca and Degen, Christian L and Poggio, Martino},
  journal={Nat. Rev. Phys.},
  volume={4},
  number={1},
  pages={49--60},
  year={2022},
  publisher={Nature Publishing Group UK, London},
  doi = {10.1038/s42254-021-00380-9},
  url = {https://doi.org/10.1038/s42254-021-00380-9}
}

@article{aslam2023quantum,
  title = {Quantum sensors for biomedical applications},
  author = {Aslam, Nabeel and Zhou, Hengyun and Urbach, Elana K. and Turner, Matthew J. and Walsworth, Ronald L. and Lukin, Mikhail D. and Park, Hongkun},
  journal = {Nat. Rev. Phys.},
  volume = {5},
  number = {3},
  pages = {157--169},
  year = {2023},
  publisher = {Nature Publishing Group},
  doi = {10.1038/s42254-023-00558-3}
}

@article{Du2024RMP,
  title = {Single-molecule scale magnetic resonance spectroscopy using quantum diamond sensors},
  author = {Du, Jiangfeng and Shi, Fazhan and Kong, Xi and Jelezko, Fedor and Wrachtrup, J{\"o}rg},
  journal = {Rev. Mod. Phys.},
  volume = {96},
  issue = {2},
  pages = {025001},
  numpages = {62},
  year = {2024},
  month = {May},
  publisher = {American Physical Society},
  doi = {10.1103/RevModPhys.96.025001},
  url = {https://doi.org/10.1103/RevModPhys.96.025001}
}

@article{li2026multimodal,
  title = {Multimodal scanning-probe quantum sensing of quantum materials},
  author = {Li, Senlei and Jacques, Vincent and Maletinsky, Patrick and Degen, Christian L. and Du, Chunhui Rita},
  journal = {Nat. Mater.},
  volume = {25},
  pages = {1507--1518},
  year = {2026},
  publisher = {Nature Publishing Group},
  doi = {10.1038/s41563-026-02648-w}
}

\onecolumngrid

\clearpage
\appendix
\renewcommand{\appendixname}{Supplemental Material}

\section{Decoherence Spectroscopy}
In this Supplemental Material, we present the fundamentals of decoherence noise spectroscopy. First, we relate the decoherence profile to local magnetic field fluctuations by defining the filter function and examining its time-scaling. In addition, we lay out the experimental details of measuring decoherence through fluorescence contrast $C(\tau)$. Using the time-scaling of $C(\tau)$, based on specific pulse sequences and spin-bath dynamics, we then obtain the decoherence rate $\Gamma_2$.
\subsection{Decoherence from Magnetic Noise (A Single Qubit)}\label{sm:decoh_sing_qubit}
An NV center with quantization axis $\hat{\n}_q$ and intrinsic energy splitting $\hbar \Omega$ ($\Omega= 2 \pi D_{\mathrm{gs}}=18.03~\mathrm{Grad} / \mathrm{s}$ is the NV angular frequency), is subject to a static magnetic field $\mu_0 \H$ and a time-dependent magnetic field $\B(t)$ generated by the superconductor. 
It also couples to local electric fields and crystal strains $\bm\Pi$ ($\Pi_x,\Pi_y\gg\Pi_z$). The full Hamiltonian for the spin-1 system reads
\begin{equation}
\mathcal{H}=\hbar \Omega (\hat{\n}_q \cdot \bm{\S})^2+\hbar \gamma_e\left[\mu_0 \H+\B\left( t\right)\right] \cdot \S + \hbar\Pi_x\left(S_{y,q}^2-S_{x,q}^2\right)+\hbar\Pi_y\left(S_{x,q} S_{y,q}+S_{y,q} S_{x,q}\right)
\end{equation}
where $\S=(S_x, S_y, S_z)$, $S_{x, q}=\hat{\x}' \cdot \S$, $S_{y, q}=\hat{\y}' \cdot \S$, and $(\hat{\x}',\hat{\y}',\hat{\n}_q)$ form an orthonormal tripad. We denote the electron spin gyromagnetic ratio as $\gamma_e=g\mu_B/\hbar$, the Landé $g$-factor of the NV ground state ($g\approx2$), the Bohr magneton $\mu_B$, and the reduced Planck constant $\hbar$. The MHz-level coupling terms $\Pi_x$ and $\Pi_y$ are negligible. Therefore, the Hamiltonian reduces to
\begin{equation}
\begin{aligned}
 \mathcal{H}&=\hbar \Omega (\hat{\n}_q \cdot \bm{\S})^2+\hbar \gamma_e\left[\mu_0 \H+\B\left( t\right)\right] \cdot \S \\
 &=\hbar \Omega S_z^2+\hbar \gamma_e\left[\mu_0 H_{\|}+B_{\|}(t)\right] S_z+\hbar \gamma_e\left[\mu_0 \H_{\perp}+\B_{\perp}(t)\right] \cdot \S_{\perp}\\
 &\simeq \frac{\hbar}{2}\left[\Omega+\gamma_e \mu_0 H_{\|}+\gamma_e B_{\|}(t)\right]\left(\mathbb{I}+\sigma_z\right)
\end{aligned}
\end{equation}
Here, the field components parallel to $\hat{\n}_q$ are defined as $H_{\|}=\hat{\n}_q \cdot \H$, $B_{\|}(t)=\hat{\n}_q \cdot \B(t)$. Without loss of generality, we first define the local $z$-axis along the arbitrary NV orientation $\hat{\n}_q$, and drop the in-plane field component as it is a second-order correction $\sim(\gamma_e B_\perp/\Omega)^2$ \cite{RMP_NV_sensing}. In the third line, we project the Hamiltonian onto a two-level subspace, which can be effectively viewed as a spin qubit with $S_z=S_z^2=(\mathbb{I}+\sigma_z)/2$. 
Dropping the terms containing identity $\mathbb{I}$, the qubit Hamiltonian can be further decomposed into a static component and a time-varying component, 
\begin{equation}
\begin{aligned}
\mathcal{H}_q(t)&=\mathcal{H}_{q,0}+\mathcal{H}_{q,R}(t)\\
\text{where }\mathcal{H}_{q,0}&=\frac{\hbar}{2}\left(\Omega+\gamma_e \mu_0 H_{\parallel}\right) \sigma_z, \quad \mathcal{H}_{q,R}(t)=\frac{\hbar \gamma_e}{2} B_{\parallel}(t) \sigma_z
\end{aligned}
\end{equation}
In a frame rotating at $\Omega+\gamma_e \mu_0 H_{\parallel}$, the static contribution is removed, leaving $\mathcal{H}_{q,R}(t)=\hbar \gamma_e B_{\|}(t) \sigma_z/2$. Since this Hamiltonian commutes with itself at different times, its evolution operator is
\begin{equation}
U_{q,R}(t)=\exp \left[-\frac{i}{\hbar} \int_0^t \mathcal{H}_{q,R}\left(t^{\prime}\right) d t^{\prime}\right]=\exp \left[-i \sigma_z \frac{\gamma_e}{2} \int_0^t B_{\|}\left(t^{\prime}\right) d t^{\prime}\right]=e^{-i\sigma_z\phi(t)}
\end{equation}
where the relative phase $\phi(t)=\gamma_e \int_0^t B_{\|}\left(t^{\prime}\right) d t^{\prime}/2$.
For a qubit state initialized at $\ket{+}=(\ket{\uparrow}+\ket{\downarrow})/\sqrt{2}$, the rotating-frame state evolves as $U_{q,R}(t)\ket{+}=\left[e^{-i \phi(t)}\ket{\uparrow}+e^{i \phi(t)}\ket{\downarrow}\right]/\sqrt{2}$. Here, one can find the density matrix in the ordered basis $(\ket{\uparrow},\ket{\downarrow})$ for the final pure state:
\begin{equation}
\rho_{q,R}(t)=U_{q,R}(t)\ket{+}\bra{+}U_{q,R}^{\dagger}(t)
=\frac{1}{2}\left(\begin{array}{cc}
1 & e^{-2 i \phi(t)} \\
e^{2 i \phi(t)} & 1
\end{array}\right)
\end{equation}
The normalized coherence at time $\tau$ is $\rho_{\downarrow \uparrow}(\tau)/\rho_{\downarrow \uparrow}(0)=e^{2 i \phi(\tau)}$. For a classical, jointly Gaussian (with variance $\langle\phi^2(\tau)\rangle$), zero-mean field source, averaging the relative phase of the qubit over many experimental runs gives
\begin{equation}
\begin{aligned}
\langle e^{2i \phi(\tau)}\rangle & =\frac{1}{\sqrt{2 \pi \langle\phi^2(\tau)\rangle}} \int_{-\infty}^{\infty} \exp \left[-\frac{\phi^2}{2 \langle\phi^2(\tau)\rangle}+2i \phi\right] d \phi =e^{-2\langle\phi^2(\tau)\rangle} .
\end{aligned}
\end{equation}
Next, we express the phase ensemble average through the magnetic-field correlations,
\begin{equation}
\left\langle\phi^2(\tau)\right\rangle=\left(\frac{\gamma_e}{2}\right)^2 \int_0^\tau d t_1 \int_0^\tau d t_2\left\langle B_{\parallel}\left(t_1\right) B_{\parallel}\left(t_2\right)\right\rangle
\end{equation}
As discussed in Ref.~\onlinecite{machado2023quantum}, this equation can be written in a simpler form,
\begin{subequations}\label{eq:phase_def}
\begin{align}
\left\langle\phi^2(\tau)\right\rangle&=\left(\frac{\gamma_e}{2}\right)^2 \int_{-\infty}^{\infty} \frac{d \omega}{2 \pi} W_\tau(\omega)\mathcal{N}_{\parallel}(\omega), \text{ where}\\
\mathcal{N}_{\parallel}(\omega)&=\int_{-\infty}^{\infty} d t \, e^{i \omega t}\left\langle B_{\parallel}(t) B_{\parallel}(0)\right\rangle_T \text{ is magnetic noise.} 
\end{align}
\end{subequations}
This provides Eq.~\eqref{Eq:1_phase}. 
The filter function $W_\tau(\omega)$ comes from expressing the accumulated phase variance in terms of the magnetic noise spectrum, usually captured by the switching function $y$ as $W_\tau(\omega)=|\int_0^\tau d t \, e^{-i \omega t} y(t)|^2$. 
For a generalized spin-echo sequence of $N$ instantaneous $\pi$-pulses about the initial direction of the spin qubit, each pulse is separated from adjacent pulses by $\tau / N$ and separated from the start and end of the sequence by $\tau /(2 N)$. The function $y$ for each $\pi$-pulse reads $y(t)=(-1)^i, \quad t_i \leqslant t<t_{i+1}$, which leads to the filter function,
\begin{equation}\label{eq:filter_XY-N}
W_\tau^{(\text{XY-}N\text{)}}(\omega)=\frac{16}{\omega^2} \frac{\sin ^4 (\omega \tau/4 N)}{\cos ^2 (\omega \tau/2 N)}\sin ^2\left(\frac{\omega \tau+N \pi}{2}\right)
\end{equation}
For the specific XY-8 sequence $(N=8)$ we applied in experiments,
\begin{equation}\label{eq:filterf_XY8}
W_\tau^{(\text{XY-8})}(\omega)=\frac{16}{\omega^2} \frac{\sin ^2(\omega \tau / 2) \sin ^4(\omega \tau / 32)}{\cos ^2(\omega \tau / 16)}=\tau^2 \widetilde{W}(\omega \tau) \Rightarrow \widetilde{W}_\tau^{(\text{XY-8})}(x)=\frac{16}{x^2} \frac{\sin ^2(x / 2) \sin ^4(x / 32)}{\cos ^2(x / 16)}
\end{equation}
Here, we use the dimensionless quantity $x=\omega\tau$ to define a dimensionless filter function $\widetilde{W}$.
\begin{figure}[b]
    \centering
    \includegraphics[width=0.5\linewidth]{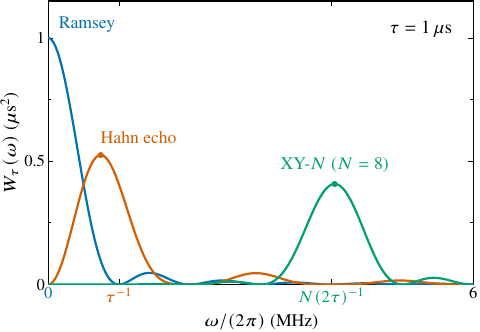}
    \caption{Frequently used filter functions, each with a marked peak.}
    \label{fig:filter_func_schematics}
    \begin{subequations}
        \begin{align}
            W_\tau^{\text{(Ramsey)}}(\omega)&=\frac{4\sin ^2(\omega \tau / 2)}{\omega^2}   \label{eq:filter_Ramsey},\\
            W_\tau^{\text{(Hahn)}}(\omega)&=\frac{16 \sin ^4(\omega \tau / 32)}{\omega^2},\\
            W_\tau^{\text{(XY-8)}}(\omega)&=\frac{16}{\omega^2} \frac{\sin ^2(\omega \tau / 2) \sin ^4(\omega \tau / 32)}{\cos ^2(\omega \tau / 16)}.
        \end{align}
    \end{subequations}
\end{figure}

Next, we discuss possible scenarios where one can construct $W_\tau(\omega)=\tau^n \widetilde{W}(\omega \tau)$. For ideal $\pi$-pulse control using standard dynamical decoupling sequences (e.g., spin echo, CPMG, or XY sequences), the $n=2$ scaling holds. To prove this, one can write $y(t)=\tilde{y}(t / \tau)$ where $\tilde{y}$ does not depend on $\tau$, $|\tilde{y}|=1$ at any time. Applying Parseval's identity to integrate the filter function over all frequencies yields the total integrated filter weight:
\begin{equation} 
\int_{-\infty}^{\infty} \frac{d\omega}{2\pi} W_\tau(\omega) = \int_0^\tau d t |y(t)|^2=\tau \Longrightarrow \tau= \tau^{n-1} \int_{-\infty}^{\infty} \frac{d x}{2 \pi}\,\widetilde{W}(x) \,. \end{equation} 
If $\widetilde{W}$ is independent of $\tau$, this equality requires $n=2$, with normalized $\widetilde{W}$ satisfying $\int_{-\infty}^{\infty} \widetilde{W}(x) \,d x/2 \pi=1$.

To engineer an arbitrary $\tau^n$ scaling, one must break this scale invariance. This can be achieved either by dynamically tuning the non-linear fractional pulse positions as a function of $\tau$, or by modifying the rigid unity scaling condition $|y(t)|=1$ via amplitude or phase modulation of the control field. The Fourier transform of $y$ gives $Y(\omega)=\int_0^\tau d t\, e^{-i \omega t} y(t)=\tau\int_0^1 d u\, e^{-i \omega u} \tilde{y}(u), ~u=t/\tau$. To achieve the target scaling, 
\begin{equation}
W_\tau(\omega)=|Y(\omega)|^2=\tau^n \widetilde{W}(\omega \tau) \implies y(t)=\left(\tau/\tau_0\right)^{\frac{n-2}{2}}y_0(t),
\end{equation}
where $y_0(t)$ represents the switching function with a baseline duration $\tau_0$.

\subsection{Decoherence from Magnetic Noise (Spin Bath Dynamics)}\label{sm:decoh_spin_bath}
Consider a spin bath in an external magnetic field $\mu_0 H\hat{\z}$, with the paralleled NV quantization axis $\hat{\n}_q=\hat{\z}$. In thermal equilibrium, the ensemble-averaged magnetization points along the applied field, while individual spins retain fluctuations about this average. If the spin is slightly driven out of equilibrium by a pulse (e.g., a microwave pulse), the magnetization vector $\m$ starts to precess at an angle $\theta$ about $\hat{\z}$ \cite{schweiger2001principles}. In the absence of relaxation, its motion is
\begin{equation}
\begin{aligned}
&m_x(t)=m \sin \theta \cos (\omega_s t),~
m_y(t)=m \sin \theta \sin (\omega_s t),~
m_z=m \cos \theta
\end{aligned}
\end{equation}
where $\omega_s/(2\pi)=\gamma_e\mu_0H$ is the Larmor frequency, and we set the initial precession phase at zero.
The magnetic moment creates a dipole field at displacement $\r=r \hat{\r}$, where $\r_{\alpha}=r_\alpha \hat{\bm\alpha}$ ($\alpha=x, y, z$) are the components of the unit vector $\hat{\r}$. The total dipolar field summing over all bath spins $j$ and its projection onto the NV axis are
\begin{equation}
\begin{aligned}
\B_{\text{dip},j}(t) & =\frac{\mu_0}{4 \pi r^3}[3(\m_j(t) \cdot \hat{\r}_j) \hat{\r}_j-\m_j(t)], \\
B_{\|}(t) & =\sum_j\hat{\z} \cdot \B_{\text{dip},j}(t)  =\frac{\mu_0}{4 \pi r^5_j}\left[(3 r_{z,j}^2-r_j^2) m_{z,j}+3 r_{z,j}(r_{x,j} m_{x,j}(t)+r_{y,j} m_{y,j}(t))\right]\\
&=\sum_j\left[\frac{\mu_0}{4 \pi r_j^5}\left(3 r_{z, j}^2-r_j^2\right) m_{z, j}(t)+B_{\mathrm{osc}, j}(t)\right], \quad B_{\mathrm{osc}, j} = \frac{3\mu_0 m_{\perp}}{8 \pi r_j^5} \sin 2\theta_j \cos \left(\omega_s t+\varphi_j\right)
\end{aligned}
\end{equation}
where we decompose $B_{\parallel}$ into a longitudinal part and an oscillating transverse part, $\cos \theta_j = r_{z, j} / r_j $. We treat $m_{z,j}$ as static over one Larmor precession period, but it may vary on longer timescales due to spin flip-flops, leading to $\delta m_{z, j}(t)=m_{z, j}(t)-\langle m_{z, j}\rangle$.
The transverse part can be neglected since the secular approximation ($\omega_s\tau\gg1$, equivalently $\mu_0H\gg0.05~\mathrm{G}$ for $\tau=1~\mu\mathrm{s}$) gives $\left\langle B_{\text{osc}, j}(t)\right\rangle\propto\tau^{-1}\int_0^\tau  \cos (\omega_s t+\varphi_j) \, dt \sim (\omega_s\tau)^{-1}\simeq 0$. Therefore, the longitudinal fluctuating field from the $j$-th spin reads
\begin{equation}
\delta B_{\|, j}(t)=B_{\|, j}(t)-\left\langle B_{\|, j}\right\rangle=\frac{\mu_0}{4 \pi r_j^3}\left(3 \cos ^2 \theta_j-1\right)\delta m_{z, j}(t)=B_{z, j}\frac{\delta m_{z, j}(t)}{m} \simeq \pm B_{z, j}
\end{equation} 
With the assumption of coherent spin precession that decays exponentially with characteristic time $\tau_c$ originating from bath spin flip-flops~\cite{Spin_bath_exp,Decoherence_NV,Klauder_Anderson_1961} (typical $\tau_c$ is in the $\mu$s range, which is inversely proportional to nitrogen concentration $\tau_c\sim1/[\mathrm{N}]$), the field fluctuations can be written as
\begin{equation}\label{eq:mag_field_corr_ensemble}
    \left\langle\delta B_{\|}(t) \delta B_{\|}(0)\right\rangle=\sum_j\left\langle B_{z, j}^2\right\rangle e^{-|t| / \tau_c}=(\Delta/\gamma_e)^2 e^{-|t| / \tau_c}
\end{equation}
Here, we defined $\Upsilon=\Delta^2 \equiv \gamma_e^2 \sum_j\langle B_{z, j}^2\rangle$ as an rms frequency fluctuation strength representing the variance of the central spin's Larmor frequency.
The noise tensor is obtained as the Ornstein--Uhlenbeck form
\begin{equation}\label{eq:noise_ensemble}
\begin{aligned}
\mathcal{N}_{\parallel}(\omega) & =\int d t\, e^{i \omega t}\left\langle\delta B_{\|}(t) \delta B_{\|}(0)\right\rangle = \left(\frac{\Delta}{\gamma_e}\right)^2 \frac{2\tau_c}{1+\left(\omega \tau_c\right)^2}
\end{aligned}
\end{equation}
Therefore, combining Eqs.~\eqref{eq:phase_def},~\eqref{eq:filter_Ramsey}, and~\eqref{eq:filter_XY-N}, we obtain the following decoherence exponents for single-NV experiments, especially the Ramsey/free induction decay (FID) sequence and general CPMG-$N$/XY-$N$ sequences:
\begin{subequations}
\begin{align}
2\left\langle\phi^2(\tau)\right\rangle^{\text{(Ramsey)}}&=\Delta^2 \tau_c^2\left(\frac{\tau}{\tau_c}-1+e^{-\tau / \tau_c}\right) = \frac{\Delta^2}{2}\tau^2 -\frac{\Delta^2}{6 \tau_c}\tau^3 + \mathcal{O}(\tau^4) \\
2\left\langle\phi^2(\tau)\right\rangle^{\text{(XY-}N\text{)}}&=\Delta^2 \tau_c^2 \left[\frac{\tau}{\tau_c}-2N \tanh\frac{\tau}{2N\tau_c}-\left(1-\operatorname{sech}\frac{\tau}{2N\tau_c}\right)^2\left(1- e^{-\tau/\tau_c+i\pi N}\right)\right] = \frac{\Delta^2}{12N^2\tau_c}\tau^3 + \mathcal{O}(\tau^4)  \label{eq:single_NV_streched}
\end{align}
\end{subequations}
Here, we used the Taylor series for $\tau/\tau_c$ over short time intervals to find the asymptotes. For $N=1$, we find the Hahn echo decoherence $2\left\langle\phi^2(\tau)\right\rangle\simeq \Delta^2(12\tau_c)^{-1}\tau^3$; for $N=8$, we find the XY-$8$ decoherence $2\left\langle\phi^2(\tau)\right\rangle\simeq \Delta^2(768\tau_c)^{-1}\tau^3$.

For NV ensemble experiments, $\Delta$ and $\tau_c$ follow the probability distributions $P(\Delta)$ and $P(\tau_c)$. To find $P(\Delta)$, one can use the probability distribution of the ensemble frequency $P_{\ens}(\omega)$. As discussed in Ref.~\onlinecite{Abragam1961}, for a dilute and randomly distributed dipole bath in the thermodynamic limit, $P_{\ens}(\omega)$ can be approximated by a Lorentzian distribution. The distribution of frequency shift for a fixed $\Delta$ of an NV can be approximated by a Gaussian $P(\omega\mid \Delta)=(\sqrt{2 \pi} \Delta)^{-1} \exp (-\omega^2 / 2\Delta^2)$ \cite{spin_dynamics_ens}, then we obtain $P(\Delta)$ following 
\begin{equation}
\begin{aligned}
    P_{\ens}(\omega) & =\int_0^{\infty} P(\Delta) P(\omega \mid \Delta) \, d \Delta \implies e^{-\Delta_\ens \tau}=\int_0^{\infty} P(\Delta) e^{-\Delta^2 \tau^2 / 2} \, d \Delta\\
    &\implies e^{-\sqrt{2}\Delta_\ens \sqrt{s}}=\int_0^{\infty} P_\Upsilon(\Upsilon) e^{-\Upsilon s} \, d \Upsilon ,\quad s=\tau^2/2 ,
\end{aligned}
\end{equation}
where we have used the Fourier transform $\tilde{P}_{\ens}(\tau) = \exp(-\Delta_\ens \tau)$ and $\tilde{P}(\tau\mid\Delta) = \exp(-\Delta^2 \tau^2/2)$. Using $d \Upsilon=2 \Delta d \Delta$, we may inverse Laplace transform the second line to find $P_\Upsilon(\Upsilon)=\Delta_\ens(\sqrt{2 \pi} \Upsilon^{3 / 2})^{-1} \exp (-\Delta_\ens^2/2 \Upsilon)$, indicating that $\Delta^2$ follows a Lévy distribution. Then, we find $P(\Delta)=2 \Delta P_\Upsilon(\Delta^2)$, given by
\begin{equation}\label{eq:distribution_Delta}
P(\Delta)=\sqrt{\frac{2}{\pi}} \frac{\Delta_{\ens}}{\Delta^2} \exp \left(-\frac{\Delta_{\ens}^2}{2 \Delta^2}\right) \,.
\end{equation}
This is an inverse half-normal distribution with a peak at $\Delta=\Delta_\ens/\sqrt{2}$.

One can find that the leading-order contrast decay profile for Ramsey is given by
\begin{equation}
    \exp\left[-2\left\langle\phi^2(\tau)\right\rangle^{\text{(Ramsey)}}_\ens\right]=\int_0^{\infty} \exp \left(-\frac{\Delta^2}{2} \tau^2\right) P(\Delta) \, d \Delta = \exp(-\Delta_\ens\tau) 
\end{equation}
However, the experimentally extracted Ramsey signal is always noisy and easily affected by environmental fluctuations.

The decay profile for XY-$N$ is
\begin{equation}\label{eq:decay_profile_XY-N} 
\begin{aligned}
    \exp\left[-2\left\langle\phi^2(\tau)\right\rangle^{\text{(XY-}N\text{)}}_\ens\right]&=\int_0^{\infty} \exp\left\{-\Delta^2 \tau_c^2 \left[\frac{\tau}{\tau_c}-2 N \tanh\frac{\tau}{2 N\tau_c}-\left(1-\operatorname{sech}\frac{\tau}{2 N\tau_c}\right)^2\left(1- e^{-\tau/\tau_c}\right)\right]\right\}  P(\Delta) \, d \Delta \\
    &=\exp \left\{-\sqrt{2} \Delta_{\ens} \tau_c \left[\frac{\tau}{\tau_c}-2 N \tanh \frac{\tau}{2 N \tau_c}-\left(1-\operatorname{sech} \frac{\tau}{2 N \tau_c}\right)^2\left(1-e^{-\tau / \tau_c}\right)\right]^{\frac12}\right\} \\
    &=\exp \left[-\left(4\left\langle\phi^2(\tau)\right\rangle^{\text{(XY-}N\text{)}}\right)^{\frac12}\right]\simeq \exp \left(-\frac{\Delta_{\ens} \tau^{3 / 2}}{N \sqrt{6 \tau_{c, \ens}}}\right)
\end{aligned}
\end{equation}
Here, in the second line, we applied the Gaussian integral identity $\int_0^{\infty} \exp [-(u-\beta/u)^2] d u=\sqrt{\pi}/2$, for $\beta \geqslant 0$. In the last line, we assume that $P(\tau_c)$ is concentrated around $\tau_{c,\ens}$~\cite{Decoherence_NV}, keeping the expansion in the leading order when $\tau/\tau_{c,\ens}\ll1$. In general, applying the ensemble average using $\int d\Delta\,P(\Delta)$ gives $2\left\langle\phi^2(\tau)\right\rangle_{\ens}=[4\left\langle\phi^2(\tau)\right\rangle]^{\frac12}$, which can be directly related to single-NV decoherence exponents. Ideally, the $T_2$ noise of Ramsey and XY-$N$ can be connected. 

The stretched exponent $p$ can be found by the following derivative
\begin{equation}\label{eq:stretched_exponent}
\begin{aligned}
    \exp\left[-2\left\langle\phi^2(\tau)\right\rangle\right]&=\exp\left[-(\tau \Gamma)^{p}\right] \implies p(\tilde{\tau})=\frac{d \ln [2\left\langle\phi^2(\tau)\right\rangle]}{d \ln \tilde{\tau}},\quad \tilde{\tau}=\tau/\tau_c
\end{aligned}
\end{equation}

\subsection{Decoherence Measurement}\label{sm:decoh_measmure}
\begin{figure}[!h]
    \centering
    \includegraphics[width=1\linewidth]{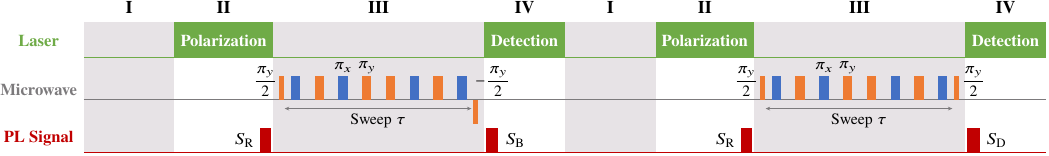}
    \caption{Pulse sequences of decoherence measurements: Two consecutive cycles divided into four stages across three synchronized channels: Laser, Microwave, and Photoluminescence (PL) Signal.
    Green lasers are used during stage II for polarization and stage IV for detection.
    Microwave pulses are applied during stage III to first rotate the spin state into a superposition of $|0\rangle$ and $|1\rangle$, allow it to evolve while a DD sequence (e.g., XY-8) is applied for a duration $\tau$, and then rotate it back.
    PL signals are collected before and after stage III, recorded as reference $S_{\mathrm{R}}$, bright-state $S_{\mathrm{B}}$, and dark-state $S_{\mathrm{D}}$. 
    }
    \label{fig:pulse_sequence}
\end{figure}

Figure~\ref{fig:pulse_sequence} illustrates the pulse sequence applied in the experiments, where $\tau$ denotes the total free evolution time between the initial $(\pi/2)_y$ microwave pulse and the final $-(\pi/2)_y$ [or $+(\pi/2)_y$] projection pulse during Stage III of a dynamical decoupling (DD) sequence. 
Specifically, after waiting for $100~\mu\mathrm{s}$ in the dark for charge equilibration (idle Stage I), a $15~\mu\mathrm{s}$ green laser pulse ($\lambda = 532~\mathrm{nm}$) in Stage II polarizes the NV centers into the $|m_s = 0\rangle$ state, at the end of which a reference photoluminescence (PL) signal ($S_{\mathrm{R}}$) is recorded. 
In Stage III, an initial $(\pi/2)_y$ pulse prepares the spin into a coherent superposition state, followed by an eight-pulse XY-8 sequence consisting of alternating $\pi_x$ and $\pi_y$ pulses ($\pi_x$-$\pi_y$-$\pi_x$-$\pi_y$-$\pi_y$-$\pi_x$-$\pi_y$-$\pi_x$) swept over the evolution time $\tau$. The first cycle concludes Stage III with a $-(\pi/2)_y$ projection pulse to map the final spin coherence onto the bright $|m_s = 0\rangle$ state, yielding the PL signal $S_{\mathrm{B}}$ during the Stage IV detection laser pulse. Conversely, the second cycle concludes with a $+(\pi/2)_y$ pulse to project the spin state onto the dark $|m_s = \pm 1\rangle$ state, recorded as $S_{\mathrm{D}}$.
Using differential readout, we obtain the normalized fluorescence contrast as a function of the variable time interval $\tau$,
\begin{equation}
    C(\tau)=\frac{S_{\mathrm{B}}(\tau)-S_{\mathrm{D}}(\tau)}{S_{\mathrm{R}}}
\end{equation}
For the ensemble decoherence measurement, the fluorescence contrast decays with a stretched exponential of time 
\begin{equation}\label{eq:str_exp}
C_{2,\ens}(\tau) \propto \exp\left[-\left(\frac{\tau}{T_2}\right)^{p_{2,\ens}}\right].
\end{equation}
Define the decoherence rate $\Gamma_2=1/T_2$. The noise from the sample can be calculated by
\begin{equation}\label{eq:def_Gamma_2}
\begin{aligned}
    \exp\big[-\big(\tau\Gamma_2^\mathrm{IC}\big)^{p_{2,\ens}}\big] &= \exp\big[-\big(\tau\Gamma_2^\mathrm{OOC}\big)^{p_{2,\ens}}\big] \exp\big[-\big(\tau\Gamma_2\big)^{p_{2,\ens}}\big] \\
    \implies\left(\Gamma_2\right)^{p_2,\ens} &= \left(\Gamma_2^\mathrm{IC}\right)^{p_2,\ens} - \left(\Gamma_2^\mathrm{OOC}\right)^{p_2,\ens},
\end{aligned}
\end{equation}
where $\Gamma_2^\mathrm{IC}$ and $\Gamma_2^\mathrm{OOC}$ are decoherence rates measured by the diamond in contact and out of contact with the sample.
To ensure the value inside the parentheses is non-negative, any negative result is floored at zero. 
For single-NV measurement, replace $p_{2,\ens}\to p_2$.

\section{Noise Dynamics}
In this Supplemental Material, we build up a theoretical framework that can describe the magnetic noise from activated dynamics. We first prove that the configuration hopping rate is Arrhenius-type under the Kramers approximation using the mean first-passage time. Then, we examine the diffusion tensor in the configuration space and show its proportionality to the real-space diffusion constant. We finally relate the vortex density-density correlation functions to the hopping-induced diffusion and extract the energy barrier.
\subsection{Mean First-Passage Time}\label{sm:mfpt}
Start from the forward Fokker--Planck equation \cite{Kamenev} for the probability distribution $P(X,t)$ of finding the stochastic system at configuration coordinate $X$ at time $t$:
\begin{equation}\label{eq:forward_FP}
\begin{aligned}
\partial_t P(X, t)&=-\partial_X\left[-\partial_X V(X) P(X, t)-\partial_X[D_{\mathrm{th}}(X) P(X, t)]\right.\\
\implies\partial_t P&=\hat{L} P, \text{ where } \hat{L}=\partial_X^2 V \cdot+\partial_X V \cdot \partial_X+D_{\mathrm{th}}(X) \cdot \partial_X^2
\end{aligned}
\end{equation}
where $V$ stands for potential and $D_{\mathrm{th}}$ is the thermal diffusion constant. The solution for this linear differential equation is $P(X, t)=e^{\hat{L} t} P(X, 0)$. For absorbing boundary conditions, $P=0$; for reflecting boundary conditions, $\partial_X P=0$. 

The mean first-passage time $\tau(X_0)$ is the average time required for a particle starting at an arbitrary configuration $X_0$ to cross the barrier, and it is governed by the backward Fokker--Planck equation \cite{gardiner1985handbook}. The following concepts of survival probability $G$ can be used to find the mean first-passage time (MFPT),
\begin{subequations}
\begin{align}
G(X, t) &\equiv \int_{\mathcal{D}_b} d X \,P\left(X, t \mid X, 0\right)\\
\tau\left(X_0\right)&=\int_0^{\infty} t \frac{\partial [1-G(X_0, t)]}{\partial t} d t=\int_0^{\infty} G\left(X_0, t\right) d t
\end{align}
\end{subequations}
The survival probability, $G\left(X_0, t\right)$, measures the likelihood that a diffusing particle starting at configuration $X_0$ remains safely within a bounded domain up to time $t$ without hitting an absorbing boundary. Mathematically, it is defined by integrating the transition probability density $P\left(X, t \mid X_0, 0\right)=e^{\hat{L} t}\delta(X-X_0)$ over the bounded domain $\mathcal{D}_b$.
The MFPT is evaluated by the time-averaging of the escaping probability, $1-G(X_0, t)$. It can be simplified as $\int_0^{\infty} G\left(X_0, t\right) dt$ by integrating by parts by integrating by parts and using the boundary conditions $G\left(X_0, t=0\right)=1$ and $G\left(X_0, t=\infty\right)=0$.

By the definition of an adjoint $\langle f, \hat{L} P\rangle=\langle\hat{L}^{\dagger} f, P\rangle$ for a smooth function $f$, the backward operator $\hat{L}^{\dagger}$ must satisfy the inner product relationship $\int_{-\infty}^{\infty} f(X)[\hat{L} P(X)] d X=\int_{-\infty}^{\infty} [\hat{L}^{\dagger} f(X)] P(X) d X$. Expanding the left-hand side and integrating by parts (once for the drift term, twice for the diffusion term), and assuming that the boundary terms at $\pm\infty$ vanish, we find the backward operator,
\begin{equation}\label{eq:backward_FP}
\begin{aligned}
\int_{-\infty}^{\infty} f(X)[\hat{L} P(X)] d X & =\int_{-\infty}^{\infty} f(X)\left[\partial_X\left[\left(\partial_X V\right) P\right]+D_{\mathrm{th}} \partial_X^2 P\right] d X \\
& =-\int_{-\infty}^{\infty}[\partial_X f(X)]\cdot(\partial_X V) \cdot P\, d X+\int_{-\infty}^{\infty}\partial_X^2\left[D_{\mathrm{th}} f(X)\right]\cdot P\, d X \\
\Longrightarrow \hat{L}^{\dagger} & =-\partial_X V \cdot \partial_X+\partial_X^2D_{\mathrm{th}}(X)  
\end{aligned}
\end{equation}
The survival probability satisfies $\partial_t G=\hat{L}^{\dagger} G$. When this operator acts on the MFPT, it yields $\hat{L}^{\dagger} \tau(X_0)=\int_0^{\infty} \hat{L}^{\dagger} G(X_0, t) d t=\int_0^{\infty} \partial_t G(X_0, t)=G(X_0, \infty)-G(X_0, 0)=-1$, which provides the MFPT evolution equation:
\begin{equation}\label{eq:mfpt_evol}
\hat{L}^{\dagger} \tau(X_0)=-1
\end{equation}
Next, we can find the potential dependence of the MFPT from the above differential equation. Consider a potential well in metastable equilibrium at configuration $X_m$ and a barrier in unstable equilibrium at $X_b$. Here, we consider a reflecting boundary at $-\infty$ and an absorbing boundary at the top of the barrier $X_b$. For a spatially independent diffusion constant $D_{\mathrm{th}}$, the solution for MFPT evolution Eq.~\eqref{eq:mfpt_evol} can be found as \cite{gardiner1985handbook}
\begin{equation}
\tau\left(X_m\right)=\frac{1}{D_{\mathrm{th}}} \int_{X_m}^{X_b} d X_2\, \exp\left[\frac{V(X_2)}{D_{\mathrm{th}}}\right] \int_{-\infty}^{X_1} d X_1\, \exp\left[-\frac{V(X_1)}{D_{\mathrm{th}}}\right]
\end{equation}
In the limit where the barrier height $U=\Delta V$ dominates the diffusion scale $D_{\mathrm{th}}$, we can apply the saddle-point or quadratic approximation to evaluate the integral \cite{Pontryagin_Andronov_Vitt_1933}: for the metastable well bottom, $V(X) \simeq V\left(X_m\right)+\frac{1}{2} \omega_m^2\left(X-X_m\right)^2$; for the absorbing barrier top, $V(X) \simeq V\left(X_b\right)-\frac{1}{2} \omega_b^2\left(X-X_b\right)^2$. Evaluating the double integral yields
\begin{equation}
\tau\approx\frac{1}{D_{\mathrm{th}}} \int_{-\infty}^{\infty} d X_2\, \exp\left[\frac{V\left(X_b\right)-\frac{1}{2} \omega_b^2\left(X_2-X_b\right)^2}{D_{\mathrm{th}}}\right] \int_{-\infty}^{X_2} d X_1\, \exp\left[-\frac{V\left(X_m\right)+\frac{1}{2} \omega_m^2\left(X_1-X_m\right)^2}{D_{\mathrm{th}}}\right]=\frac{2 \pi}{\omega_m \omega_b} e^{U / D_{\mathrm{th}}}
\end{equation}
where the potential difference $U=V(X_b)-V(X_m)$. The prefactor $2 \pi /\left(\omega_m \omega_b\right)$ implies that the MFPT depends entirely on the geometric shapes of the potential well and the barrier. For free, unhindered thermal diffusion in a continuous, viscous medium, the Einstein relation $D_{\mathrm{th}}=\mu k_B T$ \cite{Einstein1905} holds under the rescaled potential $\mu V$, ensuring that both quantities share the same dimensions in Eqs.~\eqref{eq:forward_FP}~and~\eqref{eq:backward_FP}.
The escape time is exactly the MFPT under the Kramers approximation ($U\gg k_B T$) \cite{Kramers1940}, and it also follows the empirical Arrhenius law \cite{Arrhenius1889b}, where the rate of activated hopping over an energy barrier scales exponentially with the ratio $U/k_B T$:
\begin{equation}\label{eq:kramers}
\tau^{-1}=\tau_0^{-1} e^{-U / k_BT}.
\end{equation}
$\tau_0^{-1}$ is the attempt frequency, which is defined as the inverse of the microscopic time, typically in the MHz range \cite{Kwok_2016}.

\subsection{Diffusive Motion from Vortex Configuration Hopping}\label{sm:vortex_diffusion}
Consider a 2D system of $N$ vortices, and treat them as classical objects. In the $2N$-dimensional configuration space, the instantaneous microstate is
\begin{equation*}
\X=\left(\bm\rho_1, \bm\rho_2, \ldots, \bm\rho_N\right) \in \mathbb{R}^{2 N}
\end{equation*}
Suppose that the potential energy landscape $U(\X)$ consists of discrete local minima (metastable basins) in $\X_\alpha$. Escape or thermal activation events move the configuration state from basin $\alpha$ across the barrier $\Delta U_{\alpha \beta}$ to neighboring basins $\beta$ by displacement $\Delta\X_{\alpha\beta}=\X_\beta-\X_\alpha$. Let $P_\alpha(t)$ be the probability of occupying basin $\alpha$ at time $t$, which evolves through the master equation \cite{vankampen2007stochastic}:
\begin{equation}
\partial_t P_\alpha(t)=\sum_{\beta}\left[\nu_{\beta \alpha} P_\beta(t)-\nu_{\alpha \beta} P_\alpha(t)\right]
\end{equation}
where $\nu_{\alpha\beta}$ denotes the transition rate from basin $\alpha$ to $\beta$. If an effective generalized force $\bm{F}_{\config}=(\f_1, \f_2, \ldots, \f_N)$ acts along the path, the effective energy barrier for the forward (backward) process becomes $\Delta U_{\alpha\beta} \mp \bm{F}_{\config} \cdot\Delta\X_{\alpha\beta}$.
Under the Kramers approximation, the forward transition rate follows the Arrhenius law [Eq.~\eqref{eq:kramers}]:
\begin{equation}
\nu_{\alpha\beta}=\nu_{\alpha\beta,0}\exp\left(-\frac{\Delta U_{\alpha \beta}-\bm{F}_{\config} \cdot\Delta\X_{\alpha\beta}}{k_B T}\right)
\end{equation}
The ensemble-averaged position in the configuration space is $\langle\X(t)\rangle=\sum_\alpha \X_\alpha P_\alpha(t)$. The time derivative of $\langle\X(t)\rangle$ gives the drift velocity $\v_{\mathrm{d},\config}$. The half time derivative of the covariance tensor $\operatorname{Cov}(\X(t))=\left\langle\X \X^T\right\rangle-\langle\X\rangle\langle\X\rangle^T$ provides the diffusion tensor $\D_{\config}$.
\begin{subequations}
\begin{align}
\v_{\mathrm{d},\config} &= \frac{d}{d t}\langle\X(t)\rangle = \sum_\alpha P_\alpha(t) \sum_{\beta} \nu_{\alpha \beta} \Delta \X_{\alpha \beta} \\
\D_{\config} &= \frac12\frac{d}{d t}\operatorname{Cov}(\X(t)) = \frac{1}{2}\left[\frac{d}{dt}\langle \X\X^T \rangle - \left(\frac{d}{dt}\langle \X \rangle\right)\langle \X \rangle^T - \langle \X \rangle\left(\frac{d}{dt}\langle \X \rangle\right)^T\right] \nonumber\\
&= \frac{1}{2} \sum_\alpha P_\alpha(t) \sum_\beta \nu_{\alpha \beta}\left[\Delta \X_{\alpha \beta} \Delta \X_{\alpha \beta}^T+\left(\X_\alpha-\langle\X(t)\rangle\right) \Delta \X_{\alpha \beta}^T+\Delta \X_{\alpha \beta}\left(\X_\alpha-\langle\X(t)\rangle\right)^T\right]  .   \label{eq:diffusion_config}
\end{align}
\end{subequations}
Defining the local mean drift velocity $\alpha$ as $\v_{\alpha,\config} \equiv \sum_\beta \nu_{\alpha \beta} \Delta \X_{\alpha \beta}$, the last two cross terms in Eq.~\eqref{eq:diffusion_config} vanish identically when $\v_{\alpha,\config}$ is independent of basin $\alpha$ (e.g., in a spatially homogeneous configuration space or an unbiased landscape with symmetric escape rates), since $\sum_\alpha P_\alpha(t)\left(\X_\alpha-\langle\X(t)\rangle\right)=\bm{0}$. Neglecting the cross terms equivalently treats each hopping as an uncorrelated random walk in configuration space, the diffusion tensor reduces to
\begin{equation}
\D_{\config}=\frac{1}{2} \sum_\alpha P_\alpha(t) \sum_\beta \nu_{\alpha \beta}\Delta \X_{\alpha \beta} \Delta \X_{\alpha \beta}^T .
\end{equation} 
Using the linearity of the trace and expectation operators, we obtain $\operatorname{Tr}(\operatorname{Cov}(\X(t)))=\operatorname{Tr}\left(\left\langle\Delta \X(t) \Delta \X(t)^T\right\rangle\right)=\left\langle\operatorname{Tr}\left(\Delta \X(t) \Delta \X(t)^T\right)\right\rangle=\left\langle\|\Delta \X(t)\|^2\right\rangle$, where $\Delta \X(t) \equiv \X(t)-\langle\X(t)\rangle$.
Then, one can write $\frac{d}{d t}\left\langle\|\Delta \X(t)\|^2\right\rangle=2 \operatorname{Tr}(\D_{\config})$.
For $N$ statistically equivalent particles diffusing in $\mathrm{dim}=2$ dimensions, the mean-squared displacement of a single particle follows the standard random-walk scaling $\langle\left\|\Delta \bm\rho_n(t)\right\|^2\rangle=2\cdot \mathrm{dim} \cdot D t=4 D t$. Summing over all $N$ particles, $\|\Delta \X(t)\|^2=\sum_{n=1}^N\left\|\Delta \bm{\rho}_n(t)\right\|^2=4 N D t$, which provides the single-particle real-space diffusion constant $D$,
\begin{equation}
\frac{d}{d t}\left\langle\|\Delta \boldsymbol{X}(t)\|^2\right\rangle=4 N D =2 \operatorname{Tr}(\D_{\config}) \implies D=\frac{\operatorname{Tr}(\D_{\config})}{2 N}
\end{equation}
Since the real-space diffusion constant $D$ is directly proportional to the trace of the configuration-space diffusion tensor, it is expected to exhibit a similar Arrhenius law governed by an effective activation energy barrier $U$. 
In the absence of an external driving force (or equivalently, at zero applied current), the macroscopic drift vanishes, and the vortex configuration hopping can be treated as a diffusion-dominated process. \\
In a vortex system that fluctuates around a steady-state average background density $n_{v,0}$, we express the density $n_v(\bm{\rho}, t)=n_{v,0}+\delta n_v(\bm{\rho}, t)$, where $\delta n_v$ represents small fluctuations in the hydrodynamic limit (i.e., over length and time scales much larger than the intervortex spacing and the microscopic hopping time, respectively). Stochastic fluctuations introduce Gaussian white noise $\bm{\zeta}(\bm{\rho}, t)$, yielding an effective current $\bm{J}_{\rm{eff}}=-D \partial_{\bm{\rho}} n_v+\bm\zeta(\bm{\rho}, t)$. Following a framework for thermally activated configurational changes \cite{AndersonKim64}, we treat the collective hopping as a diffusion-dominated process. Under the condition of no drift, the continuity equation $\partial_t n_v+\bm\nabla \cdot \bm{J}_{\rm{eff}}=0$ becomes
\begin{equation}
\partial_t n_v(\bm{\rho}, t)=D \partial_{\bm\rho}^2 n_v(\bm{\rho}, t)-\partial_{\bm{\rho}} \bm{\zeta}(\bm{\rho}, t)
\end{equation}
Using Fourier transform convention, $n_v(k, \omega)=\int_{\bm{\rho}, t} e^{-i(\k \cdot \bm{\rho}-\omega t)}  n_v(x, t)$, and $\partial_t \rightarrow-i \omega ,~ \partial_{\bm{\rho}} \rightarrow i \k$,
\begin{equation}
    \left(-i \omega+Dk^2\right) n_v(k, \omega)=-i \k \cdot \bm\zeta
\end{equation}
Applying the fluctuation-dissipation theorem \cite{kuboFDT1966}, we find the vortex density-density correlation functions
\begin{subequations}
\begin{align}
\left\langle\zeta(k, \omega) \zeta\left(k^{\prime}, \omega^{\prime}\right)\right\rangle_T&=  2 \chi k_B T D \cdot \delta(k+k^{\prime}) \delta(\omega+\omega^{\prime})\\
\implies\left\langle n_v(k, \omega) n_v(-k,-\omega)\right\rangle_T&=\frac{2 k_B T \chi D k^2}{\omega^2+\left(D k^2\right)^2}   \label{eq:density_density_corr}
\end{align}
\end{subequations}

\section{Noise Scale Analysis}
In this Supplemental Material, we relate the measured decoherence noise to the diffusion constant and further to the energy barrier. We then discuss the physical origin of the energy barrier, the pinning potential $U_0$. From there, we extract the coherence length and the condensation-energy scale of the collective vortex pinning. We also demonstrate that the noise from vortex Langevin motion around pinning sites is suppressed in the MHz range.

\subsection{Noise from Diffusion}\label{sm:noise_from_pin}
As discussed in Ref.~\onlinecite{cheng2026QN}, the magnetic noise tensor detected by a single spin qubit can be expressed by the density-density correlation functions,
\begin{equation}
\begin{aligned}
\mathcal{N}_{\alpha \beta}(\omega) & =\int \frac{d^2 \k}{(2 \pi)^2} B_0^\alpha(\k) B_0^\beta(-\k) C_{n_v n_v}(\k, \omega), \text { where } \\
\B_0(\k)&=e^{-k z_0}(-i \k, k) \phi_M(k),  \quad \phi_M(\k)=\frac{\Phi_0}{k\left(1+k^2 \lambda_L^2\right)}  \frac{q}{q+k\operatorname{coth}(q d/2)}\\
C_{n_v n_v}(\k, \omega) & =\int d t \, e^{i \omega t} \int d^2 \bm{\rho}\, e^{-i \k \cdot \bm{\rho}}\left\langle n_v(\bm{\rho}, t) n_v(\bm{0}, 0)\right\rangle
\end{aligned}
\end{equation}
where $\B_0$ is the magnetic field from a vortex, with $\alpha,\beta\in\{x,y,z\}$, $\mathcal{N}_{\parallel}=\mathcal{N}_{zz}$ for $\hat\n_q=\hat{\z}$. $\phi_M$ denotes the scalar potential determined by the Carneiro--Brandt variant of the Maxwell--London equation~\cite{Carneiro_Brandt,London1935}, $q^2\equiv k^2+\lambda_L^{-2}$.

For the NV ensemble, based on spin bath dynamics, the effective noise tensor will be modified from Eqs.~\eqref{eq:mag_field_corr_ensemble}~and~\eqref{eq:noise_ensemble} to
\begin{equation}\label{eq:noise_longitudinal}
\begin{aligned}
    \mathcal{N}_{\parallel}(\omega) &=\int d t\, e^{i \omega t}\left\langle\delta B_{\|}(t) \delta B_{\|}(0)\right\rangle = \left(\frac{\Delta_\ens}{\gamma_e}\right)^2 \frac{2\tau_{c,\ens}}{1+(\omega\tau_{c,\ens})^2}, \quad \text{where } \Delta_\ens^2= \gamma_e^2 \langle\langle \sum_j B_{z, j}^2\rangle\rangle
\end{aligned}
\end{equation}
stands for the ensemble average over the fluctuation strength. The fluctuating field $B_{1,j}$ originates from the spin bath and superconducting sample. Let us focus on the noise generated by the superconducting sample: 
\begin{equation}
\begin{aligned}
\mathcal{N}_{\parallel}(\omega) & =\frac{\tau_{c,\ens}}{1+(\omega\tau_{c,\ens})^2}\int \frac{d^2 \k}{(2 \pi)^2} |B_0^z(\k)|^2 C_{n_v n_v}(\k, \omega)
\end{aligned}
\end{equation}
For the case where $z_0$ is the smallest length scale, the exponential factor $e^{-2 k z_0}$ allows momenta up to $k_{\max}\sim\left(2 z_0\right)^{-1} \gg k_{\min}=\max(\lambda_L^{-1}, d^{-1})$ to contribute. In the ultraviolet region ($k_{\min}<k<k_{\max}$), $q\simeq k$, $\operatorname{coth}(q d / 2) \simeq 1 $, $ 1+k^2 \lambda_L^2 \simeq k^2 \lambda_L^2$, and correspondingly $\left|B_0^z(\k)\right|^2 \simeq \Phi_0^2 e^{-2 k z_0}/(4 k^4 \lambda_L^4)$. In the infrared region ($0<k<k_{\min}$), $k\lambda_L\ll1$, correspondingly $\left|B_0^z(\k)\right|^2 \simeq \Phi_0^2$. Substituting the density-density correlator from Eq.~\eqref{eq:density_density_corr}, we arrive at
\begin{equation}\label{eq:noise_tensor_full}
\begin{aligned}
\mathcal{N}_{\parallel}(\omega) & =\frac{\tau_{c,\ens}}{1+(\omega\tau_{c,\ens})^2}\int \frac{d^2 \k}{(2 \pi)^2} \left|B_0^z(\k)\right|^2 C_{n_v n_v}(\k, \omega)\\
&=\frac{\tau_{c,\ens}}{1+(\omega\tau_{c,\ens})^2} \int_{0}^{k_{\max}} \frac{k\, d k}{2\pi}\left|B_0^z(\k)\right|^2 \frac{2 k_B T \chi D k^2}{\omega^2+D^2 k^4} \\
&\simeq \frac{\tau_{c,\ens}}{1+(\omega\tau_{c,\ens})^2} \left[\frac{\Phi_0^2 k_B T \chi D}{\pi} \int_0^{k_{\min }} \frac{k^3\, d k}{\omega^2+D^2 k^4}+\frac{\Phi_0^2 k_B T \chi}{4 \pi D \lambda_L^4} \int_{k_{\min}}^{k_{\max}} d k \frac{e^{-2 k z_0}}{ k^5}\right] \\
&= \frac{\tau_{c,\ens}}{1+(\omega\tau_{c,\ens})^2}\frac{\Phi_0^2 k_B T \chi}{2 \pi D}\left[\ln \left(\frac{D k_{\min }^2}{\omega}\right)+\frac{1}{8 \lambda_L^4 k_{\min }^4}\right]
\end{aligned}
\end{equation}
In the penultimate line, we use $k_{\min}\gg\ell_\omega^{-1}$ for the UV integral, in the limit of a large diffusive length scale $\ell_\omega=\sqrt{D/\omega}\gg\lambda_L, d$. Correspondingly, the logarithmic divergence becomes $\ln [1+(k_{\min} \ell_\omega)^4]\simeq 2\ln [(k_{\min} \ell_\omega)^2]$. For the experimentally applied field $\mu_0 H=100~\mathrm{G}$, the diffusive length scale is comparable to the vortex spacing, roughly $a_v\approx a_\Delta=(2\Phi_0/\sqrt{3}\mu_0H)^{\frac12}\approx500~\mathrm{nm}$. The noise scales as $1/D$ because the logarithm varies slowly when $k_{\min} \ell_\omega\gg1$. This holds in the dilute vortex limit, where the compressibility can be given by $\chi_v=n_v /\left(k_B T\right)$.

For the NV ensemble experimental DD sequence XY-$N$, using Eq.~\eqref{eq:Gamma_2_XY-8}, we can find the use the inverse proportionality of $\Delta_\ens^2\propto D^{-1}$ from Eq.~\eqref{eq:noise_tensor_full}, and relate the decoherence noise $\Gamma_2$ to diffusion constant,
\begin{equation}
    \Gamma_2^{p_{2,\ens}} \propto\Delta_\ens \propto D^{-\frac12} \propto \exp\left(\frac{U_0}{2k_B T}\right)
\end{equation}
the energy barrier $U_0(T,H)$ can be expressed as
\begin{equation}\label{eq:pin_pot_Gamma2}
    U_0(T, H)\propto 2p_{2,\ens} k_B T \ln [\Gamma_2(T, H)]
\end{equation}
where we can substitute $p_{2,\ens}=3/2$ for ensemble XY-8 experiments. For single-NV experiments, replace $2 p_{2,\ens}\to p_2$.

\subsection{Microscopic Origin of Vortex Pinning}\label{sm:micro_origin}

Consider thermally activated motion of vortex lines (or a bundle of vortex lines), which can hop across a thermal activation energy barrier $U$.
When the applied field is much greater than the single-vortex to bundle crossover field $B_{\rm sv}$, or the vortex spacing $a_v\ll\lambda_L$, the vortex density is so high that repulsion interactions are very strong. Consequently, the logarithmic divergence of these long-range vortex interactions at small separation makes local density variations energetically unfavorable \cite{AndersonKim64}. Therefore, instead of moving individually, the vortex lines may move together as a bundle (volume $\sim\lambda_L^2 L_z$) while keeping the lattice order unchanged. 
With a finite current $J$, the energy barrier is unbalanced by the drift force $f=J\Phi_0$, yielding $U(J)=U_0 \mp J\Phi_0 a_v / 2$.

The effective Hamiltonian of the vortex system can be written as 
\begin{equation}
    \mathcal{H}= N \varepsilon_{l} + \frac{1}{2}\sum_{i\neq j} V (|\bm\rho_i-\bm\rho_j|) + \sum_{i=1}^N  U_{\mathrm{pin}}(\bm\rho_i)
\end{equation}
where $\varepsilon_{l}$ is the self-energy that each vortex carries, $V$ is the interaction energy between two vortices separated by $|\bm\rho_i-\bm\rho_j|$, and $U_{\mathrm{pin}}$ is the pinning potential which can be viewed as a Delta function around each pinning site. 
We assume that the pinning potential dominates the vortex interaction repulsion, which is validated by calculations based on experimental data. A major rearrangement of vortex configuration will cost a huge amount of interaction energy penalty. Therefore, the configuration of the system is more likely to evolve towards metastable states that minimize the energy cost during the configurational change. 
The barrier during the configurational change corresponds to the depinning energy of some vortices, whereas the other vortices remain in their original positions. 

In the small-field limit where $a_v\gtrsim\lambda_L$, the single-vortex pinning dominates collective vortex pinning. The vortex line must bend by a characteristic transverse distance of one core radius $\xi$ over the longitudinal spatial defect $\xi_z$ to realize elastic deformation \cite{Blatter2003}, leading to a cylindrical volume of $\sim\pi\xi^2\xi_z$~\cite{Pin_pot_YBCO}. One can consider a free energy density \cite{Fetter1969}, which captures the energy difference between superconducting and metallic states in the London limit \cite{Fetter1969,Gorter1935},
\begin{equation}
    \Delta f_{\mathrm{ns}} = \frac{\mu_0 H_c^2}{2}, \quad \mu_0 H_c(0)=\frac{\Phi_0}{2 \sqrt{2} \pi \lambda_L(0) \xi(0)}
\end{equation}
where $H_c(T)$ is the thermodynamic critical field.
As proposed by the two-fluid model Ref.~\onlinecite{Gorter1935} and experimentally demonstrated by Ref.~\onlinecite{cuprate_free_energy}, a good approximation of $H_c(T)$ is 
\begin{equation}
    H_c(T) = H_c(0)\left[1-(T/T_c)^2\right].
\end{equation}
Therefore, as discussed in Eq.~\eqref{Eq:5_pinning_energy}, the single-vortex pinning potential is 
\begin{equation}
\begin{aligned}
U_0= \frac{\mu_0 H_c^2}{2} \cdot \pi\xi^2 \xi_z,
\end{aligned}
\end{equation}
where the critical divergence of the coherence length is $\xi(T)=\xi(0)\left(1-T / T_c\right)^{-\nu}$, the mean-field theory provides $\nu=1/2$ \cite{Ginzburg_Landau}. Furthermore, we consider a scaling of $\xi_z(T)$ as
\begin{equation}
    \xi_z(T)=\xi_z(0)\left(1-T / T_c\right)^{-\nu_z}.
\end{equation}
For a type-II superconductor, as one field-cools below $T_c$, the system may first go into a liquid state, then a solid state. The liquid state, compared to the solid state, has a very small activation energy since the vortices are mobile. The corresponding $T_2$-noise is very close to zero. Therefore, it is useful to choose the temperature around the melting point as the reference energy level for $U_0$.

\begin{figure}[h]
    \centering
    \includegraphics[width=0.5\linewidth]{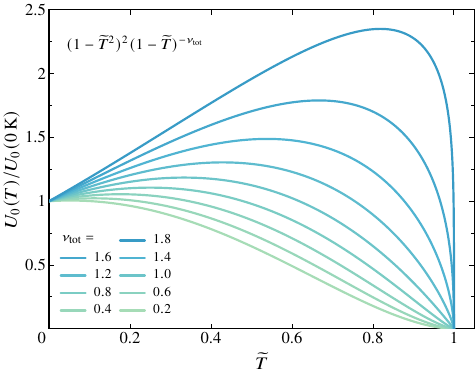}
    \caption{Analytical normalized pinning potential varies with rescaled temperature $\widetilde{T}$. 
    }
    \label{fig:U_analytical}
\end{figure}

Normalized $U_0(T)$ can therefore be obtained by
\begin{equation}
    U_0(T)/U_0(0~\mathrm{K}) = (1-\widetilde{T}^2)^2(1-\widetilde{T})^{-\nu_{\mathrm{tot}}}, \quad \widetilde{T}=T/T_c,
\end{equation}
as plotted in Fig.~\ref{fig:U_analytical}, with a maximum at temperature $\widetilde{T}_{\mathrm{peak}}=\nu_{\rm{tot}}/(4-\nu_{\rm{tot}})$, $\nu_{\rm{tot}}$ counts the total critical exponents.

\subsubsection{BSSCO Experiments Analysis}

For the NV ensemble $T_2$-noise measurement of $\sim200$-$\mathrm{nm}$-thick thin-film Bi$_2$Sr$_2$CaCu$_2$O$_{8+\delta}$(BSCCO), the XY-8 DD sequence is applied. Substituting $N=8$ in Eq.~\eqref{eq:single_NV_streched} and~\eqref{eq:decay_profile_XY-N} and using $\tau_c=\tau_{c,\ens}$, the decay profile reads
\begin{equation}
\begin{aligned}
    \exp\left[-2\left\langle\phi^2(\tau)\right\rangle^{\text{(XY-8)}}_{\ens}\right]&
    =\exp \left\{-\sqrt{2} \Delta_{\ens} \tau_c \left[\frac{\tau}{\tau_c}-16 \tanh \frac{\tau}{16 \tau_c}-\left(1-\operatorname{sech} \frac{\tau}{16 \tau_c}\right)^2\left(1-e^{-\tau / \tau_c}\right)\right]^{\frac12}\right\}
\end{aligned}
\end{equation}
Therefore, using Eq.~\eqref{eq:stretched_exponent}, the time-dependent stretched exponent for the XY-8 is 
\begin{equation}\label{eq:stretched_exponent_p_XY8}
    p_{2,\ens}^{\text{(XY-8)}}(\tilde{\tau})=\frac{d \ln [2\left\langle\phi^2(\tau)\right\rangle^{\text{(XY-8)}}_{\ens}]}{d \ln \tilde{\tau}}= \frac{\tilde{\tau} \,d[\left\langle\phi^2(\tau)\right\rangle^{\text{(XY-8)}}]/d\tilde{\tau}}{2\left\langle\phi^2(\tau)\right\rangle^{\text{(XY-8)}}}  = \begin{cases}
        3/2, &\tilde{\tau}\ll1,\\[8pt]
        1/2, &\tilde{\tau}\gg1.
    \end{cases}
\end{equation}
When $\tilde{\tau}\ll1$, the stretched exponent takes $p_{2,\ens}=3/2$, which was observed in the experiment as shown in Fig.~\ref{fig:stretched_exp_p_NbSe2}.
\begin{figure}[t]
    \centering
    \includegraphics[width=1\linewidth]{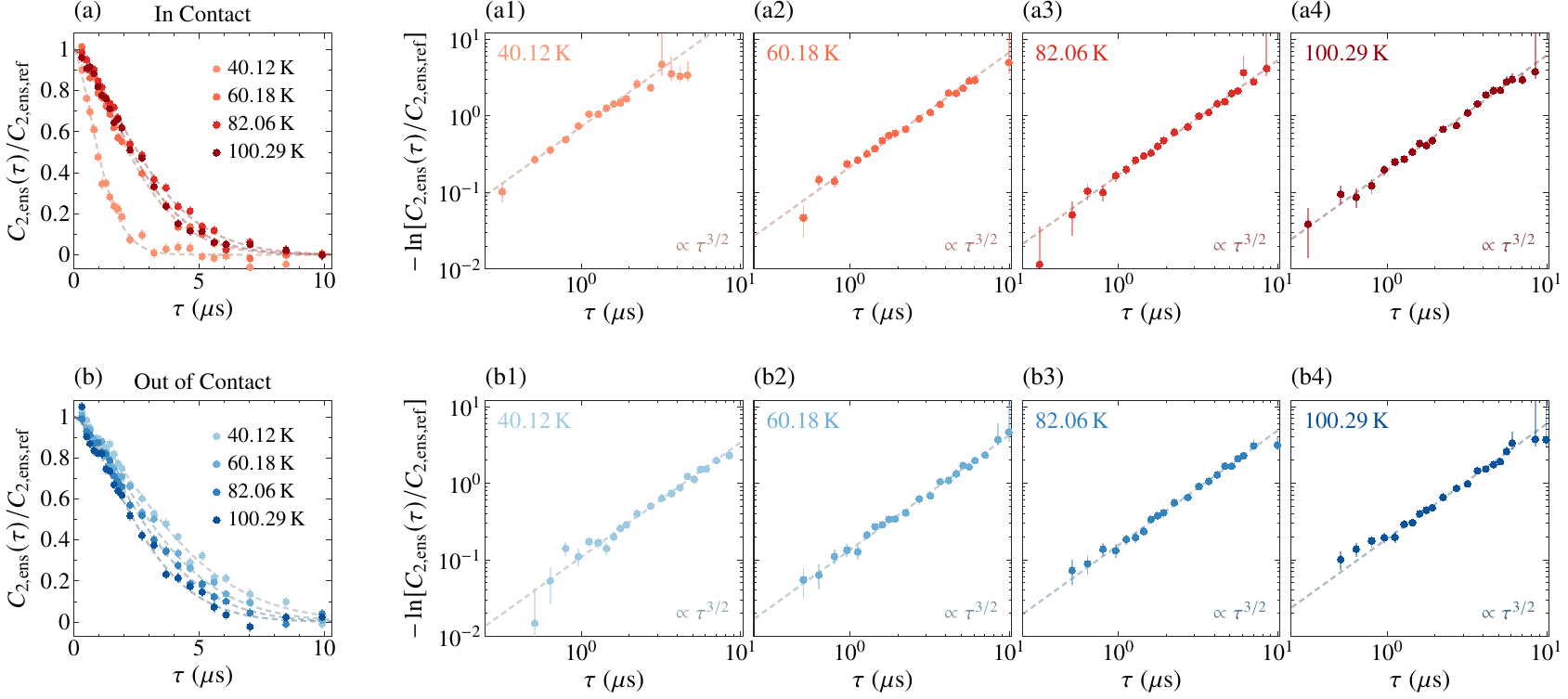}
    \caption{$200~\mathrm{G}$ BSCCO experiment: Extraction of the stretched exponent of $C_{2,\ens}(\tau)$ decay using Eq.~\eqref{eq:str_exp}, $C_{2, \mathrm{ ens}}(\tau) = C_{2, \mathrm{ens,ref}}\cdot e^{-\left(\tau\Gamma_2\right)^{p_{2,\ens}}}$, $C_{2, \mathrm{ens,ref}}=C_{2, \mathrm{ ens}}(0)$.
    (a) NV-sample in-contact and (b) out-of-contact relative fluorescence contrast.
    }
\label{fig:stretched_exp_p_BSCCO}
\end{figure}
\begin{equation}\label{eq:def_Gamma_2_BSCCO}
\left(\Gamma_2\right)^{3/2} = \left(\Gamma_2^\mathrm{IC}\right)^{3/2} - \left(\Gamma_2^\mathrm{OOC}\right)^{3/2},
\end{equation}
From Eqs.~\eqref{eq:decay_profile_XY-N} and~\eqref{eq:def_Gamma_2}, we relate the noise to ensemble-averaged magnetic field fluctuations
\begin{equation}\label{eq:Gamma_2_XY-8}
    \Gamma_2^{3 / 2}=\frac{\Delta_{\ens} }{8 \sqrt{6 \tau_{c, \ens}}}   \iff  \Gamma_2=\frac{\Delta_{\ens}^{2/3} }{4 \sqrt[3]{6 \tau_{c, \ens}}}
\end{equation}

\begin{figure}
    \centering
    \includegraphics[width=0.45\linewidth]{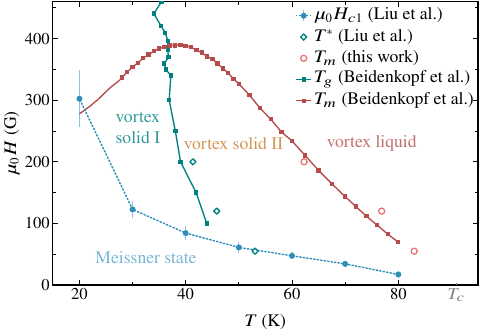}
    \caption{Vortex phase diagram. $T^*$ and $T_m$ are based on Fig.~\subfigref{fig:Gamma_2_exp_BSCCO}{(a)}. In comparison with Beidenkopf et al. \cite{Vortex_Phase_Diagram}.}
    \label{fig:comparison_HT}
\end{figure}

The $T_2$-noise results are shown in Fig.~\subfigref{fig:Gamma_2_exp_BSCCO}{(a)}, we can first identify the vortex solid-liquid melting point by finding the intersection of the two linear asymptotes, which corresponds to the first-order transition point. Compared with Ref.~\onlinecite{Vortex_Phase_Diagram}, we find our $T_m$ matches their $T_m$ determined by the equilibrium magnetization method. The peak of our decoherence measurement $T^*$ matches their reported glass transition point, as shown in Fig.~\ref{fig:comparison_HT}.

Using the relation in Eq.~\eqref{eq:pin_pot_Gamma2} (for the NV ensemble), we can try to compute $U_0$ by Eq.~\eqref{eq:pin_pot_Gamma2},
\begin{equation}\label{eq:pin_pot_shift}
U_{0}(T, H)=3 k_B T \ln \left(\Gamma_2 / \Gamma_{2, m}\right)+\Delta U.
\end{equation}
and fit with the single-vortex pinning potential
\begin{equation}\label{eq:pin_pot_fit}
U_{0,\mathrm{fit}}(T, H)=\frac{\mu_0 H_c(T)^2}{2} \xi^{2}(T) \xi_z(T) = \frac{\mu_0 H_c(0)^2}{2} \xi^{2}(0) \xi_z(0) \cdot \left[1-(T/T_c)^2\right]^2 (1-T/T_c)^{-2\nu+\nu_z}.
\end{equation}
as shown in Fig.~\subfigref{fig:Gamma_2_exp_BSCCO}{(b)}. The fitting is based mainly on data points in the vortex solid phase $T<T_m$, with $2\nu+\nu_z$ and $\xi_z(0)$ as free parameters. The fitted energy value is then shifted by $\Delta U$ to make sure $U_0(T_c, H)=0$. Here, we have used $\lambda_L(0)=260~\mathrm{nm}$, $\xi(0)=1.6~\mathrm{nm}$ and $T_c=91~\mathrm{K}$ to find $H_c(T)$ \cite{bsccolondon}. We collect the fitted parameters in the following table.

\begin{table}[h]
    \centering
    {
\renewcommand{\arraystretch}{1.5}
    \begin{tabular}[t]{cccc}
\hline\hline Field & $2\nu+\nu_z$ & $\xi_z(0)~(\mathrm{nm})$ & $\Delta U ~ (\mathrm{meV})$  \\  \hline
 $55~\mathrm{G}$ & $1.61$ & $11.27$ & $84.16$ \\
 $120~\mathrm{G}$ & $1.46$ & $10.68$ & $77.28$ \\
 $200~\mathrm{G}$ & $1.27$ & $11.12$ & $76.13$ \\
\hline\hline
\end{tabular}
}
    \caption{Fitted parameters for Fig.~\subfigref{fig:Gamma_2_exp_BSCCO}{(b)}.}
    \label{tab:fit_para_BSCCO}
\end{table}

As shown in Table~\ref{tab:fit_para_BSCCO}, as the applied field increases from $55~\mathrm{G}$ to $120~\mathrm{G}$, using the mean-field exponent $\nu=0.5$, the fitted exponent $\nu_z$ drops from $\sim0.6$ to $\sim0.2$, indicating a pronounced suppression of the interlayer Josephson coupling and a dimensional crossover from a three-dimensional state toward a quasi-two-dimensional (2D) superconducting state. In addition, $\xi_z(0)\approx 11~\mathrm{nm}$, corresponds to 7 layers of bilyaer CuO$_2$, with each interlayer spacing roughly $1.55~\mathrm{nm}$. As temperature increases, the effective vortex-pinning size expands.

An estimate of the interaction scale across the superconducting bilayar CuO$_2$ with thickness  $d_s=0.32~\mathrm{nm}$ for $\rho_0=500~\mathrm{nm}$ ($\mu_0 H = 100~\mathrm{G}$), $\lambda_L=300~\mathrm{nm}$ gives $V(\rho_0)\simeq \Phi_0^2 d_s (2 \pi \mu_0 \lambda_L^2)^{-1} K_0(\rho_0/\lambda_L) \approx 2.07~\mathrm{meV}$ \cite{cheng2026QN}. 

\subsubsection{NbSe$_2$ Experiments Analysis}
\begin{figure}[b]
    \centering
    \includegraphics[width=1\linewidth]{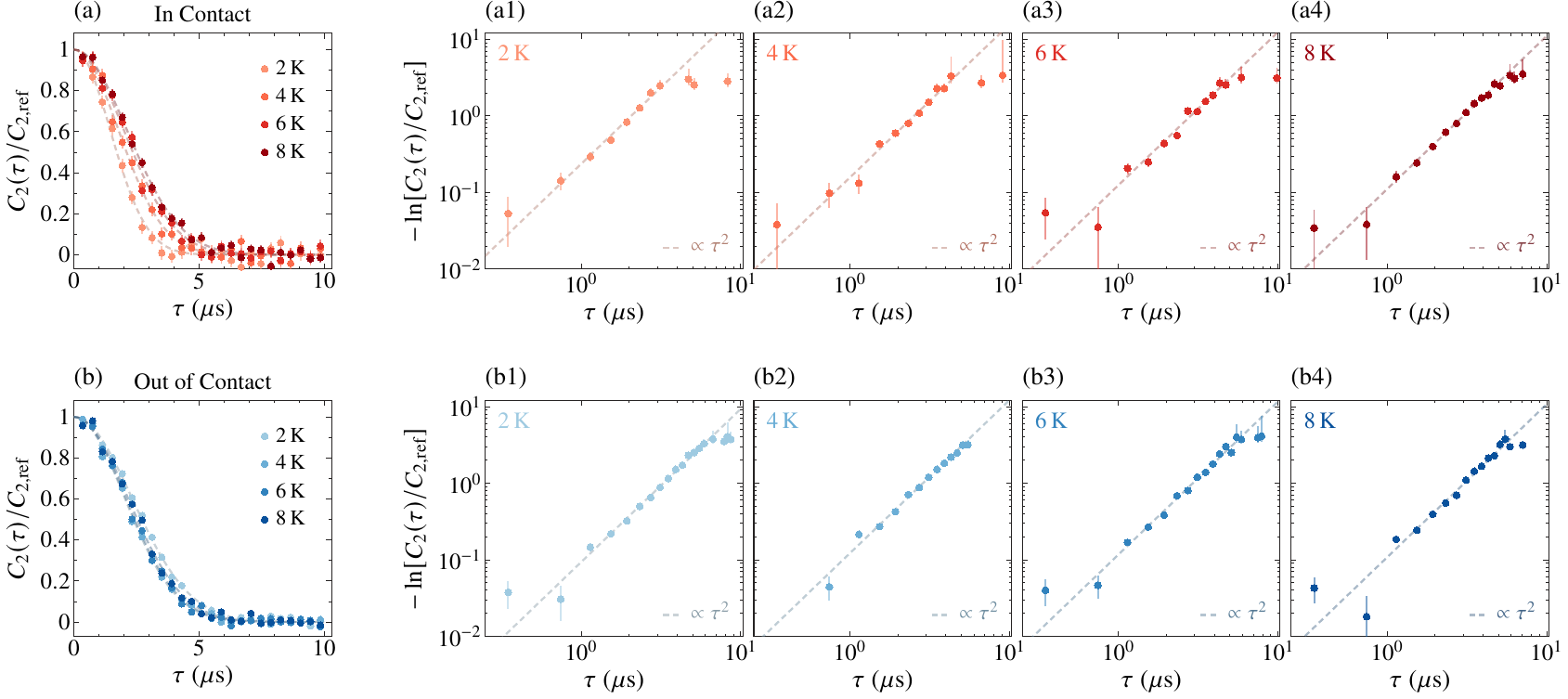}
    \caption{$2000~\mathrm{G}$ NbSe$_2$ experiment~\cite{NbSe2_raw_data}: Extraction of the stretched exponent of $C_2(\tau)$ decay using Eq.~\eqref{eq:str_exp}, $C_{2}(\tau) = C_{2, \mathrm{ref}}\cdot e^{-\left(\tau\Gamma_2\right)^{p_{2}}}$, $C_{2, \mathrm{ref}}=C_{2}(0)$.
    (a) NV-sample in-contact and (b) out-of-contact relative fluorescence contrast.
    }
    \label{fig:stretched_exp_p_NbSe2}
\end{figure}

For the single-NV $T_2$-noise measurement of $5.1$-$\mathrm{nm}$-thick thin-film NbSe$_{2}$, the applied DD sequence is a spin Hahn echo (equivalently XY-1). Substituting $N=1$ in Eq.~\eqref{eq:single_NV_streched}, the critical exponent reads,
\begin{equation}
    2\left\langle\phi^2(\tau)\right\rangle^{\text{(Hahn)}}=\Delta^2 \tau_c^2 \left(\frac{\tau}{\tau_c}-3+4 e^{-\tau / 2 \tau_c}-e^{-\tau / 2 \tau_c}\right)
\end{equation}
Therefore, using Eq.~\eqref{eq:stretched_exponent}, the time-dependent stretched exponent for the Hahn echo is 
\begin{equation}
    p_2^{\text{(Hahn)}}(\tilde{\tau}=\tau/\tau_c)=\frac{d \ln [2\left\langle\phi^2(\tau)\right\rangle^{\text{(Hahn)}}]}{d \ln \tilde{\tau}}=\frac{\tilde{\tau}\left(1-2 e^{-\tilde{\tau} / 2}+e^{-\tilde{\tau}}\right)}{\tilde{\tau}-3+4 e^{-\tilde{\tau} / 2}-e^{-\tilde{\tau}}}  = \begin{cases}
        3, &\tilde{\tau}\ll1,\\
        1, &\tilde{\tau}\gg1.
    \end{cases}
\end{equation}
The stretched exponent transitions from $p_2=3$ to $p_2=1$ as $\tilde{\tau}$ increases. For the intermediate time interval where $\tilde{\tau}$ is comparable to 1, especially around $\tau\approx3\tau_c$, $p_2\approx 2$, which was observed in the experiment as shown in Fig.~\ref{fig:stretched_exp_p_NbSe2}.
\begin{equation}\label{eq:def_Gamma_2_NbSe2}
\left(\Gamma_2\right)^{2} = \left(\Gamma_2^\mathrm{IC}\right)^{2} - \left(\Gamma_2^\mathrm{OOC}\right)^{2},  \quad  \Gamma_2^{2} \propto \Delta^2 
\end{equation}

\begin{figure}[h]
    \centering
    \includegraphics[width=1\linewidth]{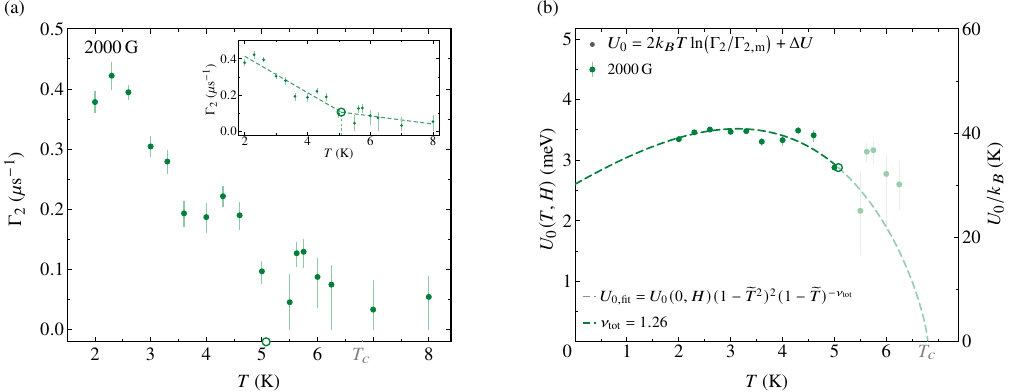}
    \caption{(a) Single-NV Measured $\Gamma_2(T)$ for thin-film NbSe$_2$ under applied field $\mu_0H=2000~\mathrm{G}$ \cite{jayaram2025probing,NbSe2_raw_data}. $\Gamma_2$ is defined by the $1/p_2$-th power of the difference between the $p_2$-th powers of the in-contact and out-of-contact noise [Eq.~\eqref{eq:def_Gamma_2}], $p_2=2$.
    Inset: around the vortex solid-liquid first-order transition, with hollow points denoting fitted melting temperatures, $T_m=5.08~\mathrm{K}$, extracted similarly to Fig.~\subfigref{fig:Gamma_2_exp_BSCCO}{(a)}. 
    Effective pinning potential $U_0(T,H)$ based on Eq.~\eqref{eq:pin_pot_Gamma2_singleNV} and fitted $U_{0,\mathrm{fit}}(T,H)$ (dashed lines) based on $T<T_m$ data [Eq.~\eqref{eq:pin_pot_fit}].
    The reference potential is chosen as $U_0(T_c, H)=0$.
    }
    \label{fig:Gamma_2_exp_NbSe2}
\end{figure}

The T2-noise results are shown in Fig.~\subfigref{fig:Gamma_2_exp_NbSe2}{(a)}, we can similarly find the melting temperature $T_m\approx 5~\mathrm{K}$. The single NV is tilted from $\hat{\z}$ by a polar angle $\theta$, the magnetic noise is $\mathcal{N}_{\parallel}'=[(\mathcal{N}_{xx}+\mathcal{N}_{yy})(1+\cos ^2 \theta)+\mathcal{N}_{zz} \sin ^2 \theta]$, $\theta=\arccos (3^{-1/2})$. The noise is proportional to the same dynamical kernel $C_{n_v n_v}(\omega)$ as in Eq.~\eqref{eq:noise_tensor_full}, the difference is $\Gamma_2^{p_2}\propto \Delta^2 \propto D^{-1} \propto \exp(U/k_B T)$.
Using the single-NV stretched exponent $p_2=2$, the pinning potential is related to the decoherence noise by
\begin{equation}\label{eq:pin_pot_Gamma2_singleNV}
    U_0(T, H)= 2 k_B T \ln [\Gamma_2(T)/\Gamma_2(T_m)] + \Delta U
\end{equation}
Applying similar fitting formulas as provided in Eqs.~\eqref{eq:pin_pot_Gamma2_singleNV} and~\eqref{eq:pin_pot_fit} (assuming single-vortex pinning), with $\lambda_L(0)=235~\mathrm{nm}$ (where this thin-film penetration depth is fitted by Fig.~1d of \cite{jayaram2025probing} using the same methods as in the Ref.~\onlinecite{thiel2016quantitative,Thiel_2019}), $\xi(0)=7.4~\mathrm{nm}$ \cite{nader2014critical_NbSe2} and $T_c=6.8~\mathrm{K}$ \cite{jayaram2025probing}, we obtain the fitted parameters in the following table.

\begin{table}[h]
    \centering
    {
\renewcommand{\arraystretch}{1.5}
\begin{tabular}[t]{cccc}
\hline\hline Field & $2\nu+\nu_z$ & $\xi_z(0)~(\mathrm{nm})$ & $\Delta U ~(\mathrm{meV})$ \\  \hline
 $2000~\mathrm{G}$ & $1.26$ & $0.34$ & $2.89$ \\
\hline\hline
\end{tabular}
}
    \caption{Fitted parameters for Fig.~\subfigref{fig:Gamma_2_exp_NbSe2}{(b)}.}
    \label{tab:fit_para_NbSe2}
\end{table}

For the mean-field exponent $\nu=0.5$, the fitted $\nu_z\approx0.2$ shows that the vortices of NbSe$_2$ are very quasi-2D. Fitted $\xi_z(0)$ is much smaller than the 2H-NbSe$_2$ $\hat{c}$-axis lattice constant $1.25~\mathrm{nm}$, but very close to the Se-Nb–Se trilayer thickness $\sim 0.34~\mathrm{nm}$.
This small $\xi_z$ can also be understood from the glassiness of the tilted columnar defects \cite{eley2018glassy_NbSe2}.

\subsection{Noise from Langevin Dynamics}\label{sm:noise_Langevin}

As discussed in Ref.~\onlinecite{NV_T_H_mechanisms}, at relatively low temperatures, phonon-mediated NV interactions are suppressed, and dipolar coupling dominates. The depolarization rate ($T_1$-noise) is $\Gamma_{1} = 3 \gamma_e^2 \mathcal{N}_{\perp}/2$ under the weak-coupling Markovian transition between $|m_s=0\rangle \leftrightarrow |m_s= \pm 1\rangle$ approximation, where the transverse magnetic noise is from the field components perpendicular to the NV axis,
\begin{equation}
    \mathcal{N}_{\perp}(\omega)=\int_{-\infty}^{\infty} d t \, e^{i \omega t}\left\langle B_x(t) B_x(0)+B_y(t) B_y(0)\right\rangle_T  .
\end{equation}
Since the dipolar magnetic field scales as $r^{-3}$, the magnetic noise from an independent fluctuator scales as $r^{-6}$.

For the $T_1$-noise detected by a single NV in the spin bath, one can propose $\Gamma_1=Q\sum_j r_j^{-6}$, where $Q$ represents the coupling strength. Given that this single NV has fixed distances to other fluctuators, the decay profile will not produce a stretched exponent after bath averaging. The fluorescence contrast is proportional to $\exp(-\Gamma_1 \tau)$.

For the NV ensemble, the decay profile of ensemble fluorescence contrast (omitting background decay) is obtained by averaging over the local bath fluctuators probed by the ensemble, given as
\begin{equation}
\begin{aligned}
    C_{1,\ens}(\tau) &= \langle e^{-\Gamma_1 \tau} \rangle_{\mathrm{bath}} = \langle \textstyle\prod_j\exp(-Q \tau r_j^{-6}) \rangle_{\mathrm{bath}}\\
    &= \prod_{j=1}^N \frac{1}{V}\int_{\mathrm{bath}}d^3 r_j \,  e^{-Q \tau /r_j^{6}}  = \left(\frac{1}{V} \int_{\mathrm{bath}} d^3 r \, e^{-Q \tau / r^6}\right)^N \\
    &\simeq \lim_{N\to\infty} \left[1-\frac{n}{N} \int_{\mathrm{bath}}d^3 r\left(1-e^{-Q \tau / r^6}\right) \right]^N  =\exp \left[- n \int_{\mathrm{bath}}  d^3 r \left(1-e^{-Q \tau / r^6}\right)\right]\\
    &=\exp \left[-n \int_{-d}^{z_0} d z \int_0^{\infty} 2 \pi\rho\,  d \rho\left(1-e^{-Q \tau /\left[\rho^2+\left(z-z_0\right)^2\right]^3}\right)\Theta\left(r-r_{\min }\right)\right]\\
    &=\exp \left\{-2 \pi n\left[\int_{r_{\min}}^{z_0+d} r^2\left(1-e^{-Q \tau / r^6}\right) d r+\left(z_0+d\right) \int_{z_0+d}^{\infty} r\left(1-e^{-Q \tau / r^6}\right) d r\right]\right\} \\
    \implies -\ln C_{1, \mathrm{ens}}(\tau) &= \begin{cases}
    \dfrac{2 \pi n }{3 r_{\min }^3}\left[1-\dfrac{r_{\min }^3}{4 (z_0+d)^3}\right] Q \tau , & Q \tau \ll r_{\min }^6, \vspace{2pt}\\ 
    \dfrac{2 \pi^{3 / 2} n}{3}(Q \tau)^{1 / 2}, & r_{\min }^6 \ll Q \tau \ll (z_0+d)^6, \\ 
    \pi n \Gamma\left(\dfrac{2}{3}\right) (z_0+d)(Q \tau)^{1 / 3}, & Q \tau \gg (z_0+d)^6.
    \end{cases}
\end{aligned}
\end{equation}
In the second line, we replace the bath average $\langle \ldots \rangle_{\mathrm{bath}}=V^{-1}\int_{\mathrm{bath}} d^3 r$ for $N$ fluctuators. Fluctuators are randomly and independently distributed within the volume $V=\int_{\mathrm{bath}} d^3 r$, with density $n=N/V$. In the third line, the thermodynamic limit is applied \cite{energy_transfer_donor_luminescence}. In the fourth line, we consider the diamond-sample interface at $z=0$, the NV ensemble concentrated around $z_0$, and the bath fluctuators within $-d\leqslant z\leqslant z_0$ while the closest fluctuators are separated by $r_{\min}$. Evaluating the integral at relatively short times, we obtain the height-independent time-scaling $C_{1,\ens}(\tau)\propto \exp[-(\Gamma_{1,\ens} \tau)^{\frac12}]$, giving the stretched exponent of the Förster-type \cite{klafter1985direct}.

As discussed around Eq.~\eqref{eq:distribution_Delta}, the local noise variance $\Delta^2$ follows a Lévy distribution in the dilute-dipole limit. Following an analogous derivation~\cite{Depolarization_NV}, we can solve $\Gamma_1$ using inverse Laplace transform, 
\begin{equation}
\begin{aligned}
   e^{-(\Gamma_{1,\ens}\tau)^{\frac12}}&=\int_0^{\infty} P(\Gamma_1) e^{-\Gamma_1 \tau} d \Gamma_1\\
   \implies P(\Gamma_1)&=\frac{\sqrt{\Gamma_{1, \ens}}}{ \sqrt{4\pi} \Gamma_1^{3/2}} \exp \left(-\frac{\Gamma_{1, \ens}}{4 \Gamma_1}\right)
\end{aligned}
\end{equation}
The distribution is a Lévy distribution with scale parameter $\frac12$ and peaks sharply around its median, which is $1.09\,\Gamma_{1, \ens}$. Thus, experimentally, $\Gamma_{1}\approx\Gamma_{1, \ens}$ is a good approximation.

Next, we discuss the noise from the other mechanism, the Langevin dynamics of a single vortex. We demonstrate this with the specific NV ensemble experiments of BSCCO, where $C_{1,\ens}(\tau)\propto \exp[-(\Gamma_{1,\ens} \tau)^{\frac12}]$ was observed \cite{liu2025noise_BSSCO}. 
The depolarization rate ($T_1$-noise) in the GHz range ($\omega\approx\Omega$, the filter function is effectively a delta function) is dominated by Langevin dynamics of the vortex \cite{cheng2026QN}. This motion corresponds to low-energy displacement fluctuations around pinning sites. For a time-varying vortex displacement, $\u_t\equiv\u(t)$,
\begin{equation}\label{eq:vortex_langevin}
\mu_v \ddot{\u}_t=n_s h\left(\dot{\u}_t \times \hat{\z}\right)-K \u_t-\eta \dot{\u}_t+\bm{\zeta}_t \,.
\end{equation}
The LHS is the effective total force, where $\mu_v$ is the vortex mass per unit length. The RHS shows the interplay of three forces: the Magnus force $n_s h\left(\dot{\u}_t \times \hat{\z}\right)$ by the superfluid with density $n_s$, an effective restoring force which is proportional to the spring constant $K$, and a viscous drag related to viscosity $\eta$. The stochastic force $\bm{\zeta}$ satisfies the fluctuation-dissipation theorem $\langle\zeta_t^\alpha \zeta_{t^{\prime}}^\beta\rangle_T=2 (\eta/a_c) k_B T \delta^{\alpha \beta} \delta\left(t-t^{\prime}\right)$, where $a_c=1.55~\mathrm{nm}$ is the spacing between layers between neighboring $\mathrm{CuO}_2$ bilayers. Fourier transforming the above equation yields the two-point displacement correlation function.

Under the assumption of rotational symmetry, uncorrelated pairs, and identical statistical behavior after configuration averaging, the $T_1$ noise is proportional to the two-point displacement correlation function in the frequency domain $\langle\u_{\omega} \cdot \u_{-\omega}\rangle_T \equiv \int_{-\infty}^{\infty} d t \,e^{i \omega t}\langle\u(t) \cdot \u(0)\rangle_T$, a geometric factor, and the average vortex density $n_v=\mu_0 H / \Phi_0$,
\begin{equation}\label{eq:Gamma1_TH}
\begin{aligned}
\Gamma_1&=3 \gamma_e^2 \langle\langle\mathcal{N}_{xx}\rangle\rangle=\frac{3 n_v \gamma_e^2}{2}\langle \u_{\omega}\cdot \u_{-\omega}\rangle_T\int_{\text{sample}}\left|\bm{g}_{\|}(\bm{R})\right|^2,\\
\langle \u_{\omega} \cdot \u_{-\omega}\rangle_T&=\frac{\left(2\eta/a_c\right) k_B T\left\{ K^2+\left[\eta^2+\left(n_s h\right)^2\right] \omega^2\right\}}{\left\{K^2-\left[\eta^2+\left(n_s h\right)^2\right] \omega^2\right\}^2+4 \eta^2 \omega^2 K^2}= \frac{2 \bar{\eta} k_B T}{a_c n_s h \omega^2} \frac{\bar{K}^2+1+\bar{\eta}^2}{\left(\bar{K}^2-1-\bar{\eta}^2\right)^2+4 \bar{K}^2 \bar{\eta}^2}\,,
\end{aligned}
\end{equation}
where we have considered the experimentally relevant massless limit, $\mu_v\omega \ll n_s h, \eta$, and defined dimensionless quantities: $\bar{K}=K/(n_s h \omega)$ and $\bar{\eta}=\eta/(n_s h)$. 

To find the geometric factor, we use the following magnetic field from a single vortex~\cite{cheng2026QN,Carneiro_Brandt}
\begin{equation}
    \bm{B}_0(\bm{\rho}, z>0)=B_0^\rho \hat{\bm{\rho}}+B_0^z \hat{\bm{\z}}=\frac{\Phi_0}{2 \pi \lambda_L^2}\left[\left(\int_0^{\infty} \mathrm{d}k \frac{k J_1(\rho k)}{ k^2 + \lambda_L^{-2} }c_1(k) e^{-z k} \right) \hat{\bm{\rho}}+\left(\int_0^{\infty} \mathrm{d}k \frac{k J_0(\rho k)}{ k^2 + \lambda_L^{-2} }c_1(k) e^{-z k} \right) \hat{\z}\right].
\end{equation}
where $c_1(k)=q[q+k \operatorname{coth}(q d / 2)]^{-1}$, $q^2=k^2+\lambda_L^{-2}$. The fluctuating field due to displacement in the leading order is $\delta B_x=\g_{\|}\cdot\u_t$ and $\delta B_z=\g_{\perp}\cdot\u_t$. For all possible lateral equilibrium positions $\R$, the geometric factors are
\begin{equation}\label{eq:geometric_factor}
\begin{aligned}
\g_{\|}(\R)&=-\cos \theta \partial_\rho B_0^\rho \hat{\bm{\rho}}+\sin \theta \rho^{-1} B_0^\rho \hat{\bm{\theta}}, &\int_{\mathbb{R}^2}\left|\bm{g}_{\|}(\bm{R})\right|^2=\frac{\Phi_0^2}{4 \pi \lambda_L^4} \int_0^{\infty} d k \frac{k^3 c_1(k)^2 e^{-2 k z_0}}{\left(k^2+\lambda_L^{-2}\right)^2},\\
\g_{\perp}(\R)&=-\partial_\rho B_0^z \hat{\bm{\rho}} ,&\int_{\mathbb{R}^2}\left|\bm{g}_{\perp}(\bm{R})\right|^2=\frac{\Phi_0^2}{2 \pi \lambda_L^4} \int_0^{\infty} d k \frac{k^3 c_1(k)^2 e^{-2 k z_0}}{\left(k^2+\lambda_L^{-2}\right)^2},
\end{aligned}
\end{equation}
where $\int_{\text{sample}}=\int_{\mathbb{R}^2}-\int_{\mathbb{R}^2 \setminus \text{sample}}$ confines the integral within the sample region, and the out-of-sample region contributes negligibly. 

The configuration-averaged longitudinal noise is
\begin{equation}
\begin{aligned}
    \langle\langle\mathcal{N}_{zz}\rangle\rangle&=\frac{n_v}{2} \langle\u_{\omega}\cdot \u_{-\omega}\rangle_T\int_{\text{sample}}\left|\bm{g}_{\perp}(\bm{R})\right|^2 = 2\langle\langle\mathcal{N}_{xx}\rangle\rangle=\frac{2\Gamma_1}{3\gamma_e^2}, \text{ where }\Gamma_1(\omega)=\Delta_\ens^2\frac{3\tau_{c,\ens}}{1+(\omega\tau_{c,\ens})^2}
\end{aligned}
\end{equation}
is adapted from Eq.~\eqref{eq:noise_longitudinal}, for GHz range frequency $\omega\tau_{c,\ens}\gg1$, yielding a $\Delta_{\ens}^2/\omega^2$ scaling. Next, we relate the decoherence noise to the depolarization rate by Eq.~\eqref{eq:Gamma_2_XY-8},
\begin{equation}\label{eq:Gamma_1_to_Gamma_2}
    \Gamma_2(\omega)=\frac{\Delta_{\ens}^{2/3} }{4 (6 \tau_{c, \ens})^{\frac13}} =\frac{1}{4} \left[\frac{1+(\omega\tau_{c,\ens})^2}{18 \tau_{c, \ens}^2}\Gamma_1(\omega)\right]^\frac13
\end{equation}

\begin{figure}[h]
    \centering
    \includegraphics[width=0.85\linewidth]{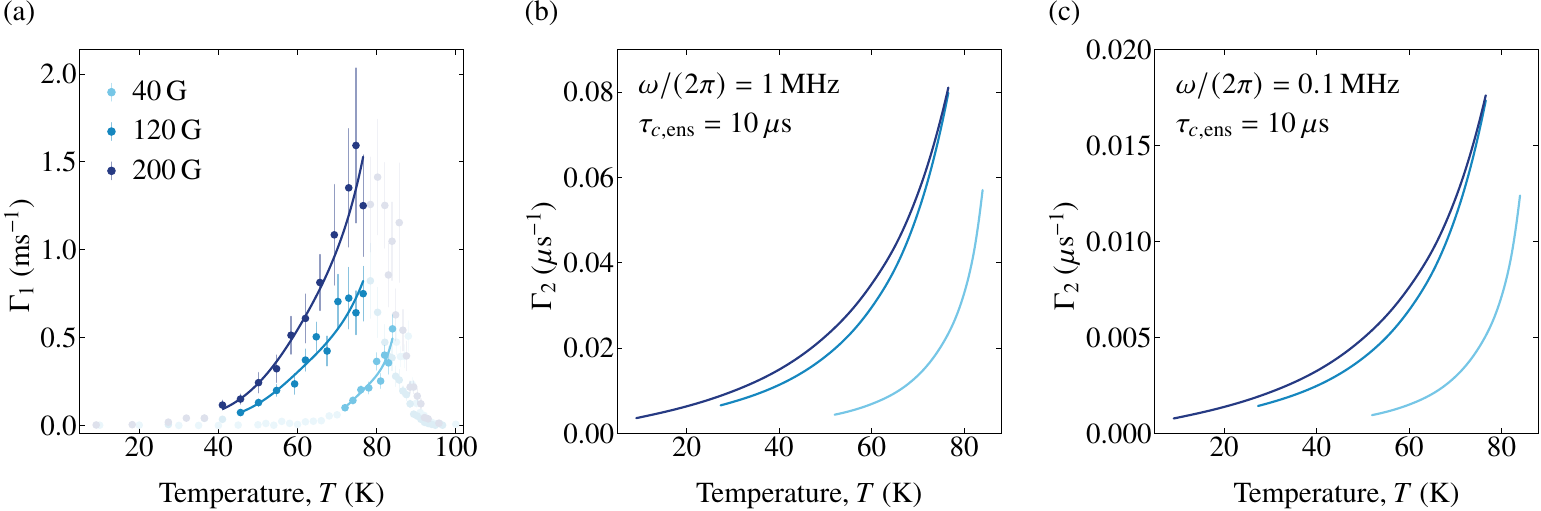}
    \caption{Noise from Langevin dynamics based on Eq.~\eqref{eq:Gamma_1_to_Gamma_2}. \cite{liu2025noise_BSSCO}}
    \label{fig:Gamma2_Langevin}
\end{figure}

Using the same parameters [$K(T)$, $n_s(T)$, $\eta(T)$] as in the Supplementary Information of Ref.~\onlinecite{liu2025noise_BSSCO}, with estimated $\tau_{c,\ens}\approx10~\mu\mathrm{s}$ from Eqs.~\eqref{eq:stretched_exponent_p_XY8} and~\eqref{fig:stretched_exp_p_BSCCO}, we find that the decoherence noise coming from Langevin dynamics is much smaller than the noise measured in experiments, as shown in Figs.~\ref{fig:Gamma2_Langevin} and~\subfigref{fig:Gamma_2_exp_BSCCO}{(a)}. Therefore, we demonstrate that Langevin dynamics is not the main mechanism for the decoherence noise.

\end{document}